\documentclass[a4paper,USenglish,cleveref,numberwithinsect]{lipics-v2021}
\hideLIPIcs
\usepackage{mathtools,booktabs,listings,tabularx}
\newcommand{\F}{\mathbb{F}}
\newcommand{\Q}{\mathbb{Q}}
\newcommand{\R}{\mathbb{R}}
\newcommand{\Z}{\mathbb{Z}}
\newcommand{\GL}{\mathrm{GL}}

\newcommand{\End}{\mathrm{End}}

\newcommand{\rad}{\mathrm{rad}}

\newcommand{\ResCP}{\mathrm{Res(CP)}}
\newcommand{\WL}{\mathrm{WL}}
\newcommand{\poly}{\mathrm{poly}}
\newcommand{\diag}{\mathrm{diag}}
\newcommand{\rank}{\mathrm{rank}}
\newcommand{\im}{\mathrm{im}}
\newcommand{\tr}{\mathrm{tr}}
\newcommand{\supp}{\mathrm{supp}}
\newcommand{\coord}{\mathrm{coord}}
\newcommand{\simcong}{\sim_{\mathrm{cong}}}

\nolinenumbers

\title{Perfect matchings for alternating matrix tuples and proofs of nonisomorphism for class-two groups of odd prime exponent}
\titlerunning{Perfect matchings for alternating matrix tuples}
\author{Minyu Chen}{Shenzhen Technology University, Shenzhen, China}{minkow@sjtu.edu.cn}{https://orcid.org/0009-0006-3406-7520}{}
\author{Guoqiang Li}{Shanghai Jiao Tong University, Shanghai, China}{li.g@sjtu.edu.cn}{https://orcid.org/0000-0001-9005-7112}{}
\authorrunning{M. Chen and G. Li}
\Copyright{Minyu Chen and Guoqiang Li}
\ccsdesc[500]{Theory of computation~Proof complexity}
\keywords{Alternating matrix tuples, perfect matchings, proof complexity, graph isomorphism, group isomorphism}
\begin{document}

\maketitle

\begin{abstract}
One way to disprove graph isomorphism is to find a set of vertices with too few possible images. We study when linear equations can certify all the exclusions needed for such a count.

Given two groups of class two and odd prime exponent $p$, when does a fixed isomorphism of their commutator subgroups extend to the groups? For each pair of quotient vectors we solve a linear system that tests the correspondence in both directions against all commutator forms. We prove that an extension exists exactly when the feasible pairs admit a perfect matching, even though the matching need not preserve addition and different pairs may use unrelated singular solutions. The criterion characterizes simultaneous congruence of alternating matrix tuples over any finite field of odd characteristic.

For nonisomorphic groups of order $m$ and commutator rank $c$, we turn the resulting deficits into refutations in resolution over cutting planes. These have constant clause width and use only the original variables of the marked incidence graphs. Construction time and bit-length are $p^{c^2}m^{O(1)}$, polynomial for $c=O(\sqrt{\log_p m})$. For a family with identical centralizer size distributions and congruent two-dimensional pencils, this gives polynomial-size refutations where tree-like resolution and negative hyper-resolution require size $m^{\Omega(\log m)}$ on the same clauses.
\end{abstract}

\section{Introduction}
\label{sec:intro}

Take a six-cycle and the disjoint union of two triangles. If we test a proposed vertex image by comparing degrees, every pair passes. We can match all six vertices, yet no matching preserves adjacency. How much information about each pair would suffice to guarantee that some isomorphism exists?

The Weisfeiler--Leman hierarchy tests consistency on small tuples~\cite{ToranWorz2022,ToranWorz2023}. A linear test on a single pair can fail even with access to all the color matrices of $2$-$\WL$. Take the nonisomorphic Shrikhande and $4\times4$ rook graphs. For every proposed match $u\mapsto v$, some matrix $S$ intertwines all corresponding color matrices and satisfies both $Se_u=e_v$ and $S^\top e_v=e_u$ (\Cref{thm:negatives}(ii)).

Group tables let us test a pair against multiplication itself. In the Latin square graphs studied by Miller~\cite{Miller1978}, cells are adjacent when they share a row, column or entry. We join each cell to its row $x$, column $y$ and entry $xy$ in a colored incidence graph. Marking the identities forces the same bijection on all three types since $x1=1x=x$.

This reduces group isomorphism to graph isomorphism, which Babai~\cite{Babai2016} solved in quasipolynomial time. Groups of class two and odd prime exponent $p$ remain a central obstacle to polynomial-time group isomorphism~\cite{GrochowQiao2021,LiQiao2017}.

For these groups, commutators give a tuple of alternating forms~\cite{BrooksbankLiQiaoWilson2020}. Once we fix the action on the commutator subgroup, we test each quotient pair against \emph{all} the forms in both directions. We prove that a perfect matching guarantees an isomorphism even if the matching fails to preserve addition. For each action that fails to extend, linear elimination excludes individual pairs and a single count rules out every bijection.

\subsection{A matching characterization of simultaneous congruence}
Let $B=(B_1,\dots,B_c)$ and $C=(C_1,\dots,C_c)$ be tuples of alternating matrices on $\F^d$. A simultaneous congruence is an invertible $g$ with $g^\top C_i g=B_i$ for every $i$. If $gu=v$, then $S=g$ and $T=(g^{-1})^\top$ satisfy the equations below. We drop the inverse relation and keep only the linear constraints
\begin{equation}\label{eq:hall-edge}
 T B_i=C_i S\quad(1\le i\le c),\qquad Su=v,\qquad T^\top v=u .
\end{equation}
Join $u$ to $v$ in the bipartite graph $\mathcal H(B,C)$ on two copies of $\F^d$ if~\eqref{eq:hall-edge} is solvable. A congruence gives a perfect matching. The difficulty with the converse is that the edges at $u_1,u_2,u_1+u_2$ can use unrelated pairs of singular matrices.

\begin{theorem}[Hall characterization]\label{thm:hall-equiv}
Over any finite field of odd characteristic, the following are equivalent for alternating tuples $B,C$ of the same size.
\begin{enumerate}[(i)]
\item $B$ and $C$ are simultaneously congruent.
\item $\mathcal H(B,C)$ has a perfect matching.
\item Each connected component of $\mathcal H(B,C)$ contains equally many left and right vertices.
\end{enumerate}
Every component containing an edge is complete bipartite. If congruence fails, there is a component whose left side $A$ satisfies $|A|>|N(A)|$, where $N(A)$ is its set of neighbors.
\end{theorem}

The reverse equation $T^\top v=u$ matters even for one form. Without it, $S=I$ and $T=0$ would witness the identity matching for every $B$ when $C=0$.

\paragraph*{A count in dimension five.}
Take $B=J\oplus 0_3$ and $C=J\oplus J\oplus 0_1$ over $\F_3$, where $J=\left(\begin{smallmatrix}0&1\\-1&0\end{smallmatrix}\right)$ and $0_k$ is the $k\times k$ zero matrix. We can count the missing images by hand.

\begin{figure}[!htb]
\centering
\includegraphics[width=0.78\linewidth]{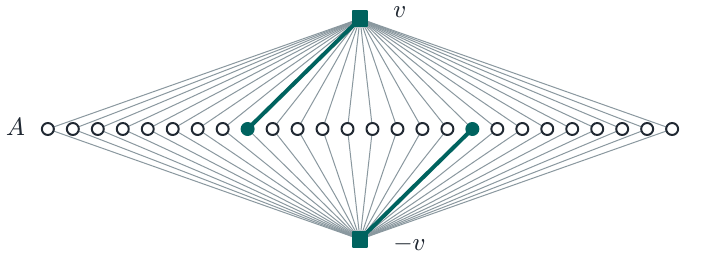}
\caption{The deficient component $K_{26,2}$ of $\mathcal H(B,C)$. Each nonzero vector of $\ker B$ (circles) can map to either nonzero vector of $\ker C$ (squares). The two heavy edges form a maximum matching, leaving $24$ circles unmatched.}
\label{fig:hall-obstruction}
\end{figure}

Start with a nonzero $u\in\ker B$. Any neighbor $v$ satisfies $Cv=CSu=TBu=0$, and $T^\top v=u$ forces $v\ne0$. So the $3^3-1=26$ nonzero vectors in $\ker B$ must share the $3-1=2$ nonzero vectors in $\ker C$. Even a maximum matching leaves at least $24$ of them unmatched (\Cref{fig:hall-obstruction}).

In fact every vertex has a neighbor. For any two nonzero radical vectors, choose adapted bases ending in those vectors and take $S=T$ to be projection onto the last coordinate in these bases. For vectors outside the radicals, start each basis with the prescribed vector and project onto the first symplectic plane. Zero pairs with zero. Transposing the intertwining equation shows that a vector outside $\ker B$ cannot map into $\ker C$.

A \emph{slice} is a linear combination of the forms, and two independent slices span a \emph{pencil}. Rank distinguishes the example above. In \Cref{prop:orthogonal-deficit} all pencils agree and every point has a neighbor. Yet in dimension $24$ over $\F_3$, $29{,}120$ points have only $27{,}716$ possible images even if each edge can recombine the target forms independently. Separate witnesses for the two point equations would admit the identity matching.

\paragraph*{From counts to a change of basis.}
Edges preserve membership in invariant subspaces of the intertwining algebra of $B\oplus C$, so a matching balances dimensions on each simple subquotient. To distinguish the two orthogonal types of a given dimension, we use the reverse equation to match the sizes of a single quadratic fibre. We then lift the isometry across the Jacobson radical. Thus a subspace or the preimage of one fibre witnesses failure (\Cref{cor:compact-hall}).

\subsection{Short refutations of group nonisomorphism}

Let $G$ have class two and odd prime exponent $p$. Write $W=G'$, $V=G/W$, $c=\dim_{\F_p}W$, and $d=\dim_{\F_p}V$, so $m=|G|=p^{d+c}$. The commutator induces an alternating bilinear map $\beta:V\times V\to W$, represented in bases by a tuple $B$ of $c$ matrices. For a second such group with the same ranks and tuple $C$, the Baer correspondence characterizes isomorphism by
\begin{equation}\label{eq:pseudo-isometry}
 g^\top C_i g=\sum_{j=1}^c r_{ij}B_j\quad(1\le i\le c),
 \qquad g\in\GL_d(\F_p),\quad R=(r_{ij})\in\GL_c(\F_p).
\end{equation}
Here $R$ acts on $G'$ and $g$ on the quotient. Fixing $R$ leaves the congruence problem for $B$ and $C^{(R)}=R^{-1}C$. The common radical $\rad(\beta)=Z(G)/W$ may be nonzero.

A refutation must justify each missing edge from the graph axioms. The indicators $X_{x,h}$ for entry matches describe a proposed table isomorphism. We read $S$ from its rows and $T$ from its columns. For representatives $x,h$ of a failed pair $u,v$, this gives
\[
\underbrace{x\mapsto h}_{\text{try an image}}
\xrightarrow{\text{rows and columns}}
\underbrace{\substack{Su=v,\ T^\top v=u\\ TB_i=C_i^{(R)}S}}_{\text{forms in }X\text{ modulo }p}
\xrightarrow{\text{eliminate}}
\underbrace{X_{x,h}\le0}_{\text{missing edge}}
\xrightarrow{\text{sum}}
|A|\le|N(A)|.
\]
Each missing edge excludes all pairs of representatives of its two cosets. Summing over a deficient set $A$ cancels the common coset size $p^c$ and contradicts $|A|>|N(A)|$.

Write $\Gamma(G)$ for the marked incidence graph (\Cref{sec:encoding}). We use resolution over cutting planes ($\ResCP$). Width counts the inequalities in a disjunction. A single inequality can count an entire set of images.

\begin{theorem}[Short refutations for small commutator rank]\label{thm:rescp}
Let $H$ be a group of order $m$ nonisomorphic to $G$. Given the two tables, a deterministic algorithm constructs a DAG-like $\ResCP$ refutation of $\Gamma(G)\cong\Gamma(H)$ in the original graph variables in time $p^{c^2}m^{O(1)}$. The refutation has bit-length $p^{c^2}m^{O(1)}$, clause width at most $11$ and $O(\log m)$-bit coefficients. The bounds also hold for the table encoding and for any normalized Latin square $H$ whose colored incidence graph is nonisomorphic to $\Gamma(G)$. Both time and size are polynomial in $m$ for $c=O(\sqrt{\log_p m})$.
\end{theorem}

\paragraph*{The role of counting.}
Return to the forms in \Cref{prop:orthogonal-deficit}. Small partial isomorphisms have many extensions in both directions, yet a perfect matching would have to pair too many isotropic vectors with too few. On the same graph clauses this yields polynomial-size $\ResCP$ refutations and $m^{\Omega(\log m)}$ lower bounds for tree-like resolution and negative hyper-resolution (\Cref{thm:separation}).

\paragraph*{Reducing the search.}
Enumerating $R$ costs a factor $p^{c^2}$. Pooling edges can erase the deficit, as just three actions in \Cref{prop:varying} admit the identity matching between nonisomorphic groups.

Over an extension field $K$, the images of $t$ pairs can determine scalar multiplication on the target derived subgroup. This saves branches when $2td+c\dim_K G'<c^2$ (\Cref{thm:unbounded-c}(i)).

Alternatively, a few slices can restrict the quotient map. For Type-A Suzuki groups of prime extension degree $d\ge5$, every independent pair passes the Hall test, yet two slices leave only $\delta_S=d+1$ dimensions of candidate maps. This gives $p^{3d+1}$ branches for $m=p^{2d}$ (\Cref{thm:unbounded-c}(ii)). For random tuples, twenty slices suffice with high probability (\Cref{cor:avg-case}).

\paragraph*{Relation to earlier work.}
We use the classification and radical lift of Brooksbank--Wilson and Ivanyos--Qiao~\cite{BrooksbankWilson2012,IvanyosQiao2019}. The latter decide congruence in $\poly(d,c,p,\log q)$ time over $\F_q$. We recover the isometry type from the sizes of point classes. The graph takes $q^{2d}$ linear solves to build and supplies a linear certificate for each missing edge. Other approaches use genus-two structure~\cite{BrooksbankMaglioneWilson2017} and tensor reductions~\cite{GrochowQiao2021}.

The encoding matters in proof complexity. Galesi, Grochow, Pitassi, and She~\cite{GalesiGrochowPitassiShe2023} prove degree lower bounds for polynomial calculus and sums of squares on compact tensor-isomorphism equations. Their polynomial-calculus bounds also cover rank comparison and $AB=I\Rightarrow BA=I$. A transfer to bit-length here would have to account for both the proof system and the expansion to $m^2=p^{2(d+c)}$ table variables.

For graph isomorphism, proof measures are closely tied to refinement~\cite{BerkholzGrohe2017,AtseriasOchremiak2018}. Tor\'an and W\"orz~\cite{ToranWorz2023} relate the Weisfeiler--Leman differentiation number to cutwidth in ordinary cutting planes. Our width measures disjunctions. Refinement also applies to groups~\cite{BrachterSchweitzer2020} and hypergraphs of group sections~\cite{BGLQW2019}.

\'{O}~Conghaile's cohomological $k$-equivalence~\cite{OConghaile2022} tests whether partial isomorphisms on at most $k$ points extend in both directions to restriction-compatible families of integer combinations of local isomorphisms. For each fixed $k$, nonisomorphic simple graphs can pass this test~\cite{Gkantzounis2026}. In~\eqref{eq:hall-edge} even a witness for one point acts on the whole space and intertwines every form. This forces exactly the subspace and quadratic fibre counts needed for isometry.

\section{Intertwining algebras and simultaneous congruence}
\label{sec:prelim}

Throughout, $\F$ has order $q=p^e$ with $p$ odd. Write $M_d(\F)$ for the matrix algebra and $\mathrm{Alt}_d(\F)=\{A\in M_d(\F):A^\top=-A\}$ for its alternating subspace. See \Cref{tab:notation} for notation.

\begin{table}[t]
\centering
\small
\caption{Notation for tuples, groups and refutations.}
\label{tab:notation}
\begin{tabularx}{\linewidth}{@{}p{2.5cm}X@{}}
\toprule
Symbol & Meaning \\
\midrule
$p, \F, q$ & Odd prime $p$; finite field $\F$ of characteristic $p$ and order $q = p^e$ \\
$d, c, m$ & Quotient rank $d = \dim_{\F_p}(G/G')$, commutator rank $c = \dim_{\F_p} G'$, group order $m = p^{d+c}$ \\
$V, W$; $V', W'$ & Quotient $V = G/G' \cong \F_p^d$ and commutator subgroup $W = G' \cong \F_p^c$ (primed for target group $H$ or $G_C$) \\
$B, C \in \mathrm{Alt}_d(\F)^c$ & $c$-tuples of $d \times d$ skew-symmetric matrices; $B \simcong C$ denotes simultaneous congruence \\
$E, *, e_B, e_C$ & Direct-sum intertwining $*$-algebra $E$ of \Cref{def:intertwining}, involution $(\widehat S,\widehat T)^* = (\widehat T^\top, \widehat S^\top)$, orthogonal idempotents $e_B, e_C$ \\
$\mathcal{H}(B,C), \equiv_E, \mathcal{K}$ & Bidirectional point-pairing graph, equivalence relation~\eqref{eq:equiv-E}, and equivalence class $\mathcal{K} \in V_\oplus/{\equiv_E}$ \\
$g,R$ & Changes of basis on the quotient and the commutator subgroup in~\eqref{eq:pseudo-isometry} \\
$k_W$ & Dimension of the commutator subgroup $W$ over an extension field $K$ in \Cref{thm:unbounded-c}(i) \\
$\delta,\delta_S$ & Dimensions of the space of pairs $(S,T)$ satisfying $TB_{\lambda_i}=B_{\lambda_i}S$ for all selected slices and of its projection onto $S$, respectively \\
$X_{x,y}$, $s_{ij}(X), t_{ij}(X)$ & Original multiplication-table Boolean variables and coordinate linear forms in $\ResCP$ \\
$\mathrm{Mod}_p(L \equiv b; M)$ & Width-$2$ gap-clause encoding of $L(X) \equiv b \pmod p$ for $0 \le L(X) \le M$ \\
\bottomrule
\end{tabularx}
\end{table}

Write $V_\oplus=V_B\oplus V_C$ for two copies of $\F^d$. We use hats for the $2d\times 2d$ matrices acting on this sum. Their $CB$ blocks are the two $d\times d$ matrices in~\eqref{eq:hall-edge}.

\begin{definition}[Simultaneous congruence and intertwining $*$-algebra]\label{def:intertwining}
Write $B\simcong C$ for $B,C\in\mathrm{Alt}_d(\F)^c$ if some $g\in\GL_d(\F)$ satisfies $g^\top C_i g=B_i$ for every $i$. For $D_i=\diag(B_i,C_i)$ define
\[
 E=\{(\widehat S,\widehat T)\in M_{2d}(\F)^2:\widehat T D_i=D_i \widehat S\text{ for all }i\},
 \qquad (\widehat S,\widehat T)^*=(\widehat T^\top,\widehat S^\top),
\]
with componentwise addition and multiplication.
\end{definition}

Closure follows from $\widehat T_1\widehat T_2D_i=D_i\widehat S_1\widehat S_2$ and $\widehat S^\top D_i=D_i\widehat T^\top$. For the coordinate projections $P_B,P_C$, the elements $e_i=(P_i,P_i)$ are complementary self-adjoint idempotents.

\begin{lemma}[Swap isometries characterize simultaneous congruence]\label{lem:swap-isom}
$B \simcong C$ if and only if there exists $z \in E$ such that $z = e_C z e_B + e_B z e_C$ (a \emph{swap} element) and $z^* z = 1_E$.
\end{lemma}
\begin{proof}
Write $z=(\widehat S,\widehat T)$ in off-diagonal blocks. Since $\widehat T^\top \widehat S=I$, the block $g=\widehat S_{CB}$ is invertible and $\widehat T_{CB}=(g^\top)^{-1}$. Thus $\widehat T_{CB}B_i=C_i\widehat S_{CB}$ gives $g^\top C_i g=B_i$. Conversely, these two blocks together with $\widehat S_{BC}=g^{-1}$ and $\widehat T_{BC}=g^\top$ give the required swap.
\end{proof}

\section{The Hall characterization}
\label{sec:hall-proof}

A matching need not preserve sums or respect cosets. We use only the counts it preserves. First we identify subspaces that no edge can leave. Counting on these subspaces and on quadratic fibres determines the isometry type of each simple factor. We then lift the resulting swap across the Jacobson radical.

\subsection{Point equivalence and the abstract Hall theorem}

Let $(E,*)$ be a finite-dimensional unital $\F$-algebra with involution and complementary self-adjoint idempotents $e_B,e_C$. On a finite-dimensional left module $M$ write $\rho:E\to\End_\F(M)$ for the action and $M=M_B\oplus M_C$ for the decomposition with $M_i=e_iM$.

Define the binary relation $\equiv_E$ on $M$ by
\begin{equation}\label{eq:equiv-E}
  x \equiv_E y \iff \exists a \in E:\quad a \cdot x = y \quad\text{and}\quad a^* \cdot y = x.
\end{equation}

\begin{lemma}[Equivalence relation and complete bipartite components]\label{lem:equiv-class}
The relation $\equiv_E$ is an equivalence relation. Its restriction to $M_B\times M_C$ defines the graph $\mathcal H(E,M)$, with witnesses in $e_C E e_B$. It has the following properties.
\begin{enumerate}[(a)]
  \item Each class $\mathcal K$ meeting both sides gives one complete bipartite component, with vertex sets $\mathcal K\cap M_B$ and $\mathcal K\cap M_C$. A class meeting only one side contributes isolated vertices.
  \item $\mathcal{H}(E, M)$ admits a perfect matching $\varphi \colon M_B \xrightarrow{\sim} M_C$ if and only if $|\mathcal{K} \cap M_B| = |\mathcal{K} \cap M_C|$ for every $\mathcal{K} \in M/{\equiv_E}$.
  \item When $|M_B| = |M_C|$ and no perfect matching exists, there is an equivalence class $\mathcal{K} \in M/{\equiv_E}$ with $|\mathcal{K} \cap M_B| > |\mathcal{K} \cap M_C|$, and $A = \mathcal{K} \cap M_B$ is a Hall witness with $N_{\mathcal{H}(E,M)}(A) = \mathcal{K} \cap M_C$.
\end{enumerate}
\end{lemma}
\begin{proof}
The identity, adjoints and products witness reflexivity, symmetry and transitivity, respectively, since $(ba)^*=a^*b^*$. For $x\in M_B$ and $y\in M_C$, replacing a witness $a$ by $e_Cae_B$ preserves both equations. Thus all cross pairs within a class are edges, and a matching exists exactly when every class is balanced. For equal side sizes any imbalance forces a surplus on the left in some class.
\end{proof}

\begin{theorem}[Abstract Hall characterization]\label{thm:abstract-hall}
In the setting above suppose
\begin{equation}\label{eq:faithful-star}
  \ker\rho \cap (\ker\rho)^* = \{0\}.
\end{equation}
Then the following conditions are equivalent.
\begin{enumerate}[(i)]
  \item There exists a swap isometry $z \in E$, i.e., $z = e_C z e_B + e_B z e_C$ and $z^* z = 1_E$.
  \item The bidirectional pairing graph $\mathcal{H}(E, M)$ admits a perfect matching $\varphi \colon M_B \xrightarrow{\sim} M_C$.
  \item For every equivalence class $\mathcal{K} \in M/{\equiv_E}$, $|\mathcal{K} \cap M_B| = |\mathcal{K} \cap M_C|$.
\end{enumerate}
\end{theorem}

A swap isometry restricts to a bijection $M_B\to M_C$ with inverse given by its adjoint, since $z^*z=1$ implies $zz^*=1$ in finite dimension. This proves (i)$\Rightarrow$(ii), and \Cref{lem:equiv-class}(b) gives (ii)$\Leftrightarrow$(iii). For (ii)$\Rightarrow$(i), fix a matching $\varphi$ and for each $u\in M_B$ choose $\alpha_u\in e_CEe_B$ satisfying
\begin{equation}\label{eq:lift-edge}
  \alpha_u \cdot u = \varphi(u) \qquad\text{and}\qquad \alpha_u^* \cdot \varphi(u) = u.
\end{equation}

\subsection{Dimensions and quadratic fibres on subquotients}

\begin{lemma}[Invariant-subspace dimension equality]\label{lem:layer-dim}
For any submodule $U\le M$ put $U_i=e_iU$. Then $\varphi$ restricts to a bijection $U_B\to U_C$. In particular $\dim_\F U_B=\dim_\F U_C$, and for $U'\le U$ the quotients $U_i/U'_i$ also have equal dimension.
\end{lemma}
\begin{proof}
The two equations in~\eqref{eq:lift-edge} give $u\in U_B$ if and only if $\varphi(u)\in U_C$. Equal cardinalities give equal dimensions over $\F$. Subtract the dimensions for $U'$ to get the quotient assertion.
\end{proof}

On a simple factor fixed by the involution, the classification in \Cref{prop:semisimple-swap} supplies a form whose adjoint realizes $*$. The following observation isolates the property of this form that the matching uses.

\begin{lemma}[Quadratic value-fibre equality]\label{lem:layer-fibres}
Put $N=U/U'=N_B\oplus N_C$ for submodules $U'\le U$, with $N_i=U_i/U'_i$. Suppose an $\F$-bilinear form with values in an $\F$-space $L$ satisfies
\[
  \langle a \cdot x, y \rangle = \langle x, a^* \cdot y \rangle \qquad \forall a \in E,\ x,y \in N.
\]
Write $Q(x)=\langle x,x\rangle$ and use bars for quotient images. For $u\in U_B$ we have $Q(\overline{\varphi(u)})=Q(\bar u)$, and for every $\lambda\in L$,
\[
  \bigl|\{x \in N_B : Q(x) = \lambda\}\bigr|
  = \bigl|\{y \in N_C : Q(y) = \lambda\}\bigr|.
\]
\end{lemma}
\begin{proof}
For $v=\varphi(u)$, adjointness and~\eqref{eq:lift-edge} give
\[
 Q(\bar v)=\langle\alpha_u\bar u,\bar v\rangle
 =\langle\bar u,\alpha_u^*\bar v\rangle=Q(\bar u).
\]
Thus $\varphi$ pairs the lifts of the two $\lambda$-fibres. Each quotient vector on side $i$ has $|U'_i|$ lifts. These multiplicities agree by \Cref{lem:layer-dim}, so the fibres have equal size.
\end{proof}

\subsection{Isometries of the semisimple quotient}

The involution preserves $I=\rad(E)$ and descends to $\overline E=E/I$. By Wedderburn--Artin and Wedderburn's little theorem, $\overline E$ is a product of matrix algebras $A_\alpha=M_{n_\alpha}(K_\alpha)$ over finite extensions of $\F$. The involution fixes each factor or exchanges it with a second factor. We need to see just one member of each orbit on $M$.

\begin{lemma}[Visibility of simple factors up to involution]\label{lem:visible-star}
Assume $\ker\rho \cap (\ker\rho)^* = \{0\}$, and let $e_\alpha \in \overline{E}$ be the central idempotent of a simple factor $A_\alpha$ of $\overline{E}$. Then at least one of $e_\alpha$ or $e_\alpha^*$ acts nontrivially (hence as the identity) on some simple $E$-composition factor $N_0 = U/U'$ of $M$.
\end{lemma}
\begin{proof}
Lift $e_\alpha$ across the nilpotent ideal $I$ to an idempotent $f\in E$. If neither $e_\alpha$ nor $e_\alpha^*$ acts nontrivially on any composition factor, both $f$ and $f^*$ lower a composition series of $M$. Their actions are nilpotent idempotents, hence zero, contradicting~\eqref{eq:faithful-star}. On a simple module a nonzero central idempotent action is the identity.
\end{proof}

\begin{proposition}[Semisimple quotient swap isometry]\label{prop:semisimple-swap}
Under the hypotheses of \Cref{thm:abstract-hall}(ii), there exists $\bar y \in \overline{E}$ such that $\bar y = \bar e_C \bar y \bar e_B + \bar e_B \bar y \bar e_C$ and $\bar y^* \bar y = 1_{\overline{E}}$.
\end{proposition}
\begin{proof}
Work one orbit at a time. By \Cref{lem:visible-star} choose a factor $A=M_n(K)$ in the orbit acting on a composition factor $N_0=U/U'\cong K^n$. The images of $e_B,e_C$ split $N_0$ into $N_B,N_C$ of equal $\F$-dimension by \Cref{lem:layer-dim}, hence of equal $K$-dimension $r=n/2$.

\paragraph*{Exchanged factors.}
If $A^*\ne A$, choose any invertible $u\in A$ interchanging $N_B,N_C$. On $A\times A^*$ take $(u,(u^{-1})^*)$. Both entries are off-diagonal since the projections are self-adjoint, and the adjoint of this pair is its inverse.

\paragraph*{Fixed factors.}
If $A^*=A$, the classification of involutions on matrix algebras over finite fields gives a nondegenerate alternating, Hermitian or symmetric form on $K^n$ with adjoint $*$. The summands are orthogonal since $\langle e_Bx,e_Cy\rangle=\langle x,e_Be_Cy\rangle=0$, so both restrictions are nondegenerate. For alternating and Hermitian forms, equal dimension already gives an isometry.

For a symmetric form let $Q(x)=\langle x,x\rangle$. The two restrictions are isometric exactly when their determinants have the same square class. Write $q_K=|K|$ and $\varepsilon(Q)=\eta((-1)^{\lfloor r/2\rfloor}\det Q)$ for the sign of a restriction, with $\eta$ the quadratic character of $K^\times$. In dimension zero both forms are trivial. For $r>0$ the Gauss-sum counts are
\[
\begin{aligned}
 r=2k\colon\quad &|Q^{-1}(0)|=q_K^{2k-1}+\varepsilon(Q)(q_K-1)q_K^{k-1},\\
 r=2k+1\colon\quad &|Q^{-1}(1)|=q_K^{2k}+\varepsilon(Q)q_K^k .
\end{aligned}
\]
The zero fibre includes the origin. For $r=1$ the second count is zero or two. The action factors through $A$, so \Cref{lem:layer-fibres} applies with $L=K$. In either parity the indicated count forces equal signs and hence an isometry.

On each fixed factor take an isometry $N_B\to N_C$ in one block and its inverse in the other. The product over all orbits gives $\bar y$.
\end{proof}

\subsection{Lifting across the Jacobson radical}

\begin{lemma}[Noncommutative odd-characteristic Hensel lifting]\label{lem:hensel}
Let $R$ be a unital ring with involution $*$ of odd prime characteristic $p$ (i.e., $p \cdot 1_R = 0$), and let $I \trianglelefteq R$ be a $*$-stable nilpotent two-sided ideal. Suppose $y \in R$ satisfies $y^* y \equiv 1 \pmod{I}$. Choose $a \ge 1$ such that $r^{p^a} = 0$, where $r \coloneqq y^* y - 1 \in I$. Then
\[
  z \coloneqq y \cdot (y^* y)^{(p^a - 1)/2} \in R
\]
satisfies $z^* z = 1$ and $z \equiv y \pmod{I}$. Moreover, if $e_B, e_C \in R$ are orthogonal $*$-symmetric idempotents with $e_B + e_C = 1$ and $y = e_C y e_B + e_B y e_C$, then $z = e_C z e_B + e_B z e_C$.
\end{lemma}
\begin{proof}
Put $k=(p^a-1)/2$. Since $y^*y$ is self-adjoint,
\[
 z^*z=(y^*y)^{2k+1}=(1+r)^{p^a}=1+r^{p^a}=1.
\]
The correction $(1+r)^k$ equals $1$ modulo $I$. If $y$ is off-diagonal then $y^*y$ is block diagonal, so the correction preserves the swap condition.
\end{proof}

\begin{proof}[Proof of \Cref{thm:abstract-hall} and \Cref{thm:hall-equiv}]
Lift $\bar y$ from \Cref{prop:semisimple-swap} to any $\tilde y\in E$. Retaining only the off-diagonal blocks gives $y=e_C\tilde y e_B+e_B\tilde y e_C$ with the same image $\bar y$. Now $y^*y\equiv1\pmod I$, so \Cref{lem:hensel} proves (ii)$\Rightarrow$(i) in \Cref{thm:abstract-hall}.

For the tuple algebra of \Cref{def:intertwining}, take $M=V_\oplus$ and $\rho(\widehat S,\widehat T)=\widehat S$. Condition~\eqref{eq:faithful-star} holds since $\widehat S=\widehat T^\top=0$ forces $(\widehat S,\widehat T)=0$. The corner equations are precisely~\eqref{eq:hall-edge}, and \Cref{lem:swap-isom} identifies swap isometries with congruences. This proves \Cref{thm:hall-equiv}.
\end{proof}

\begin{corollary}[Compact algebraic Hall witnesses]\label{cor:compact-hall}
If $B\not\simcong C$, then, after exchanging the sides if necessary, one of the following sets $A$ has $|A|>|N(A)|$. Write $U_i=e_iU$ for $i=B,C$.
\begin{enumerate}[(i)]
\item $A=U_B$ for an $E$-submodule $U$ with $\dim U_B>\dim U_C$, and $N(A)\subseteq U_C$.
\item For an orthogonal simple factor $U/U'$ as in \Cref{prop:semisimple-swap}, put $F_i=\{x\in U_i:Q(x+U')=\lambda\}$. Then $A=F_B$, $N(A)\subseteq F_C$, and $|F_B|>|F_C|$. Here $\lambda=0$ or $1$ according as the common dimension of the two summands over the factor field is even or odd.
\end{enumerate}
In the original ordering, a right-side surplus gives a left witness by complementing both sets in their respective vertex spaces. Bases for the subspaces and at most one quadratic form on the quotient specify the witness in polynomially many field entries.
\end{corollary}
\begin{proof}
The forward and reverse equations give equivalent membership in $U$ at the two endpoints. Adjointness preserves $Q$ on $U/U'$. If all subspace dimensions agree, each quotient fibre has the same lift multiplicity on both sides. If the indicated fibre counts also agree, the three cases of \Cref{prop:semisimple-swap} construct the quotient isometry, and \Cref{lem:hensel,lem:swap-isom} give congruence. Thus some pair of corresponding sets has unequal size. Edges respect the pair and its complements, and the full vertex spaces have equal size.
\end{proof}

The orientation matters even for $B=J$ and $C=0$ in dimension two. The first-coordinate action of $E$ consists of all block lower triangular matrices, so its only proper nonzero invariant subspace is $V_C$. The factor $V_\oplus/V_C$ belongs to the symplectic block for $J$, and $V_C$ belongs to an exchanged pair for the zero form. Here $V_B\setminus\{0\}$ has no neighbors.
\subsection{A Hall deficit invisible to all pencils}\label{sec:orthogonal-example}

The next example has zero common radicals and identical pencils. Its Hall deficit counts nonzero isotropic vectors of two symmetric forms.

Let $V_0=\F_p^3$, $U=\F_p^{2k}$ with $k\ge4$, and choose a basis $\omega_1,\omega_2,\omega_3$ of the alternating forms on $V_0$. Let $P_+$ be the orthogonal sum of $k$ hyperbolic planes and $P_-$ the sum of $k-1$ hyperbolic planes and an anisotropic plane. On $V_0\otimes U$ take
\[
 B_i=\omega_i\otimes P_+,\qquad C_i=\omega_i\otimes P_-\qquad (1\le i\le3).
\]
A point is a triple of vectors in $U$. Both forms contain three hyperbolic planes, enough to copy the pairing on the span of any triple. The three defining forms on each side are independent with zero common radical, so the groups have $d=6k$ and $c=3$.

\begin{proposition}\label{prop:orthogonal-deficit}
All ordered pairs of independent slices of $B$ or $C$ are congruent. For every invertible recombination of $C$, the corresponding matching graph has no isolated vertices. A single set on the left has too few neighbors even in the union of all these graphs. If the two point equations may use separate intertwining pairs, the identity matching works for the original tuples.
\end{proposition}

\begin{proof}
\emph{Pencils.} Any two independent alternating forms on $V_0$ can be written as $f_1\wedge f_2,f_1\wedge f_3$ in a dual basis. Each is decomposable and their supporting planes in $V_0^*$ meet in a line spanned by $f_1$. The two forms on $U^3$ therefore pair the first copy of $U$ with the second and third, respectively. For either $P=P_\pm$, changing coordinates by $P^{-1}$ on the last two copies makes both cross blocks identity matrices.

\emph{Separate witnesses.} Put $P=P_+$ and $Q=P_-$. Both pairs
\[
 (S_1,T_1)=(I,I_3\otimes QP^{-1}),\qquad
 (S_2,T_2)=(I_3\otimes Q^{-1}P,I)
\]
satisfy $T_jB_i=C_iS_j$ for all $i$. For every $u$, the first gives $S_1u=u$ and the second gives $T_2^\top u=u$. The constraint on isotropic vectors appears when the same pair witnesses both equations.

\emph{Possible images of a point.} First reduce an arbitrary invertible recombination of the target forms to a scalar change of $P_-$. Under the identification $x\mapsto\iota_x\mathrm{vol}$ of $V_0$ with $\bigwedge^2 V_0^*$ for a fixed volume form, pullback by $H\in\GL(V_0)$ acts as $\det(H)H^{-1}$. Every invertible recombination is therefore a scalar times a pullback. A basis change $C\mapsto J^\top C J$ transports $(S,T,v)$ in~\eqref{eq:hall-edge} to $(J^{-1}S,J^\top T,J^{-1}v)$. Taking $J$ to act on the $V_0$ factor alone, we reduce to $P=P_+$ on the left and $Q=aP_-$ on the right for some $a\ne0$.

The intertwining equations force
\[
 S=I_{V_0}\otimes L,\qquad T=I_{V_0}\otimes QLP^{-1}.
\]
Indeed, $T'=(I_{V_0}\otimes Q^{-1})T(I_{V_0}\otimes P)$ satisfies $T'(\omega\otimes I)=(\omega\otimes I)S$ for every alternating $\omega$ on $V_0$. Each line $\ell\subset V_0$ is the kernel of such an $\omega$, so $S$ preserves every $\ell\otimes U$. Using the lines spanned by $e_i$ and by $e_i+e_j$ gives $S=I_{V_0}\otimes L$. The images of the $\omega\otimes I$ span $V_0\otimes U$, forcing $T'=S$. Conversely these matrices intertwine. For points with coordinates $x_j,y_j\in U$ the remaining equations are
\[
 Lx_j=y_j,\qquad L^\dagger y_j=x_j,\qquad L^\dagger=P^{-1}L^\top Q.
\]

Given $x_1,x_2,x_3$, let $X$ be their span and put $s=\dim X\le3$. We first embed $X$ isometrically in $s$ hyperbolic planes of $Q$. If $G_X$ is the Gram matrix in a basis of $X$, the map $i(v)=(v,G_Xv/2)$ works for the hyperbolic pairing $v^\top w'+w^\top v'$, even when $G_X$ is singular.

It remains to extend $i$ to $L$ so that $L^\dagger L$ fixes $X$ pointwise. For each complementary basis vector $z$, choose $Lz$ satisfying $Q(Lz,i(x))=P(z,x)$ for all $x\in X$. The equations are solvable because $i$ is injective and $Q$ is nondegenerate. Now take $y_j=Lx_j$. Interchanging the two spaces gives a neighbor for every point on the right as well.

\emph{Counting the images.} Fix a line in $V_0$ with generator $b$. The nonzero points on $b\otimes U$ have unique expressions $b\otimes x$ with $x\ne0$. Their neighbors have the form $b\otimes Lx$ in the reduced coordinates. Since $L^\dagger Lx=x$, we have $Q(Lx,Lx)=P(x,x)$. In particular, isotropic vectors can only go to isotropic vectors.

Let $A_\pm$ be the sets of all nonzero pure tensors $b\otimes x$ with $P_\pm(x,x)=0$. A change of basis on $V_0$ permutes its lines and scaling $P_-$ preserves its zeros. Thus $N(A_+)\subseteq A_-$ even in the union of the graphs. The reverse equations and the absence of isolated vertices give equality. Multiplying the count from \Cref{prop:semisimple-swap} by the number of lines in $V_0$ gives
\[
 |A_\pm|=(p^2+p+1)\bigl(p^{2k-1}-1\ \mathbin{\pm}\ (p-1)p^{k-1}\bigr).
\]
For $p=3$ and $k=4$ each of the $13$ lines contributes $2{,}240$ points on the left and $2{,}132$ on the right. Altogether $29{,}120$ points have only $27{,}716$ possible images.
\end{proof}

The deficient set is intrinsic to the commutator map. The distinct kernels of nonzero slices are precisely the spaces $b\otimes U$ indexed by lines in $V_0$. For $u=b\otimes x\ne0$, choose $v\ne0$ in another such kernel with $u+v$ in a third. Necessarily $v=b'\otimes x$ for some $b'$ independent of $b$, and any such $b'$ works. For the corresponding commutator map $\beta$, we have $\beta(u,v)=0$ exactly when $P(x,x)=0$. Thus one can count these points directly. The edge equations explain why they must compete for the same smaller set of images under every recombination.
\subsection{Three commutator actions can hide a Hall deficit}

Write $\mathcal H_R=\mathcal H(B,R^{-1}C)$, with equations $T(RB)_i=C_iS$. The common deficit in \Cref{prop:orthogonal-deficit} need not persist in other tuples.

\begin{proposition}\label{prop:varying}
For every prime $p\equiv1\pmod3$ and $c\ge2$, two alternating maps $V^2\to\F_p^c$ with trivial radicals and spanning images admit no pseudo-isometry, yet $\bigcup_{j=1}^3\mathcal H_{R_j}$ contains the identity matching for three actions fixing a common hyperplane pointwise.
\end{proposition}

The construction assigns distinct dimensions to three symplectic blocks. A global action has to respect those dimensions. A single vector records only which blocks it meets, and every subset of three positions can be moved to its mirror image by a rotation. Appendix~\ref{app:three-actions} gives the proof.

\section{Constant-width refutations of group nonisomorphism}
\label{sec:rescp}

To express the Hall test in graph variables, we derive multiplication from incidence and read quotient coordinates from the resulting table bijection. \Cref{prop:unmarked} treats graphs without identity marks.

\begin{table}[hb]
\centering\small
\caption{Comparison of upper bounds on explicit group tables of order $m=p^n$ ($n=d+c$).}
\label{tab:baseline-bounds}
\begin{tabularx}{\linewidth}{@{}Xll@{}}
\toprule
Method & Quantity bounded & Upper bound\\
\midrule
Quotient maps (\Cref{thm:unbounded-c}(ii), $r=0$) & Bit-length at width $O(1)$ & $p^{d^2}m^{O(1)}$\\
Enumerate generator images & Refutation bit-length & $m^{d+O(1)}$\\
Hall refutation (\Cref{thm:rescp}) & Bit-length at width $O(1)$ & $p^{c^2}m^{O(1)}$\\
\midrule
Enumerate $R$, then Ivanyos--Qiao~\cite{IvanyosQiao2019} & Decision time & $p^{c^2}\poly(m)$\\
\bottomrule
\end{tabularx}
\end{table}

Put $n=\log_p m$. The Hall construction saves $d-c$ in the exponent of $m$ over quotient enumeration for $c<d$. Its $m^{c^2/n}$ factor matches the outer search in the last row. The extra output is a derivation from the graph axioms, with no variables for the algebra computed by the decision algorithm.

For fixed odd $p$, Sun~\cite{Sun2023} achieved $m^{O((\log m)^{5/6})}$ decision time in our class. Ivanyos et al.~\cite{IvanyosMendozaQiaoSunZhang2024} obtained $m^{\widetilde O(\sqrt{\log m})}$ for odd-$p$ groups of Frattini class two. At $c=\Theta(n)$ direct enumeration costs $m^{\Theta(n)}$. Sun's bound for all class-two groups is $m^{O((\log m)^{25/26}\log\log m)}$~\cite{Sun2026ClassTwo}. Other searches use collisions~\cite{Rosenbaum2013,RosenbaumWagner2015} or dynamic programming~\cite{LiQiao2017,BrooksbankLiQiaoWilson2020}.

\subsection{Input encodings and DAG-like \texorpdfstring{$\ResCP$}{Res(CP)}}\label{sec:encoding}

\paragraph*{Graph and table axioms.}
A normalized Latin square $L:Q^2\to Q$ has $L(1,x)=L(x,1)=x$. Its colored incidence graph $\Gamma(L)$ has three copies of $Q$ for rows, columns and entries, and a fourth class $Q^2$ for cells. Each of the first three classes marks its identity. Cell $(a,b)$ is adjacent precisely to row $a$, column $b$ and entry $L(a,b)$. For a group $G$ use its multiplication table to define $\Gamma(G)$.

For two such squares of order $m$, $\mathrm{Iso}_{\mathrm{graph}}(\Gamma(L),\Gamma(L'))$ uses indicators $X^\kappa_{u,u'}$ for pairs of vertices of the same type $\kappa\in\{\mathrm{row},\mathrm{col},\mathrm{ent},\mathrm{cell}\}$.
\begin{enumerate}[(G1)]
  \item Every indicator satisfies $0\le X^\kappa_{u,u'}\le1$.
  \item Each matrix $X^\kappa$ has row and column sums one. The three identity indicators $X^\kappa_{1_Q,1_{Q'}}$ equal one.
  \item If $u,u'$ are of the same noncell type and cells $v,v'$ satisfy $(u\sim v)\ne(u'\sim v')$, impose $X^\kappa_{u,u'}+X^{\mathrm{cell}}_{v,v'}\le1$.
\end{enumerate}

For normalized tables $G,H$, $\mathrm{Iso}_{\mathrm{mul}}(G,H)$ uses $m^2$ variables $X_{x,y}$.
\begin{enumerate}[(M1)]
  \item $0\le X_{x,y}\le1$, $\sum_y X_{x,y}=\sum_x X_{x,y}=1$, and $X_{1_G,1_H}=1$.
  \item \emph{Homomorphism clauses:} For all $x_1, x_2 \in G$ and $y_1, y_2 \in H$,
  \[
    (X_{x_1, y_1} \le 0) \;\vee\; (X_{x_2, y_2} \le 0) \;\vee\; (X_{x_1 x_2, y_1 y_2} \ge 1).
  \]
\end{enumerate}
Throughout, $a^\top X \le b$ is shorthand for $-a^\top X \ge -b$, and $a^\top X = b$ denotes the pair of unit clauses $a^\top X \ge b$ and $-a^\top X \ge -b$.

\paragraph*{DAG-like $\ResCP$ and proof size.}
Following Kraj\'{\i}\v{c}ek~\cite{Krajicek1998}, a clause is a disjunction of integer linear inequalities, with duplicates identified. Its width counts disjuncts. A derivation may reuse any earlier line. Each line is an input axiom, a split $(a^\top X\le b-1)\vee(a^\top X\ge b)$ for integral $a,b$, or follows by one of the rules below.
\begin{itemize}
  \item \emph{Weakening:} from $C$ infer $C \vee (a^\top X \ge b)$.
  \item \emph{Linear combination:} from $C \vee (a_1^\top X \ge b_1)$ and $C \vee (a_2^\top X \ge b_2)$ infer $C \vee ((\alpha_1 a_1 + \alpha_2 a_2)^\top X \ge \alpha_1 b_1 + \alpha_2 b_2)$ for $\alpha_1, \alpha_2 \in \Z_{\ge 0}$.
  \item \emph{Division/rounding:} from $C \vee (d a^\top X \ge b)$ with $d \in \Z_{>0}$ infer $C \vee (a^\top X \ge \lceil b/d \rceil)$.
  \item \emph{Resolution (cut):} from $C_1 \vee (a^\top X \ge b)$ and $C_2 \vee (-a^\top X \ge 1 - b)$ infer $C_1 \vee C_2$.
  \item \emph{Contradiction elimination:} from $C \vee (0 \ge 1)$ infer $C$.
\end{itemize}
\paragraph*{Branching at constant clause width.}
Suppose we want to reason under the assumption that $x$ maps into a set $F$. Write $Y=\sum_{h\in F}X_{x,h}$. We call $Y\ge1$ a \emph{pin}. To derive $\Delta$ under this assumption we derive $\Delta\vee(Y\le0)$. The extra inequality is the \emph{guard}. The same convention applies to columns.

Partition a row or column into fibres of sums $Y_i$. Add the inequalities in $\Delta\vee(Y_i\le0)$ under the common side clause $\Delta$. The resulting upper bound of zero contradicts $\sum_iY_i\ge1$, giving $\Delta$ in $O(n)$ lines for $n$ fibres.

For $k$ active pins of sum $P$ write $G_P=(P\le k-1)$. The split $G_P\vee(P\ge k)$ recovers each pin by subtracting the other upper bounds. Thus one guard suffices at every depth. \Cref{lem:guard-tree} gives the return step and costs.

A refutation ends in the empty clause. We charge every line, including the full support of its guard.

\subsection{The reduction from graphs to multiplication tables}

\begin{lemma}[Graph-to-multiplication-table simulation]\label{lem:graph-to-mul}
Let $G$ be a class-$2$ exponent-$p$ $p$-group of order $m = p^{d+c}$ ($p$ odd) with $\dim_{\F_p} G' = c$, and let $L'$ be any normalized Latin square of order $m$ on $Q'$.
\begin{enumerate}[(a)]
  \item From $\mathrm{Iso}_{\mathrm{graph}}(\Gamma(G), \Gamma(L'))$, there is a DAG-like $\ResCP$ derivation of $O(m^5)$ lines (total bit-length $O(m^7\log m)$, clause width $\le 3$, coefficients in $\{-1,0,1\}$) that derives $X^{\mathrm{row}}_{x,y} = X^{\mathrm{col}}_{x,y} = X^{\mathrm{ent}}_{x,y}$ for all $x \in G, y \in Q'$ and every axiom of $\mathrm{Iso}_{\mathrm{mul}}(G, L')$ in the original variables $X_{x,y} \coloneqq X^{\mathrm{ent}}_{x,y}$.
  \item If $L'$ is not the multiplication table of a class-$2$ exponent-$p$ $p$-group $H$ with $|H'|=p^c$, then $\mathrm{Iso}_{\mathrm{mul}}(G, L')$ has a DAG-like $\ResCP$ refutation of polynomial total bit-length and constant clause width. For group targets of class at most two and exponent $p$, the same derivation gives $X_{w,h}\le0$ for $w\in G'$, $h\notin H'$, and $X_{x,z}\le0$ for $x\notin G'$, $z\in H'$.
\end{enumerate}
\end{lemma}
\begin{proof}
For (a), each cell pair and noncell type gives $2(m-1)$ incidence mismatches, hence $6m^4(m-1)$ axioms (G3). The identity row and column identify the three indicator matrices. Caching the cells allowed by each row pin leaves just $m$ choices per column pin, so the derivation is linear in the number of mismatches.

For (b), evaluate any failed group law on pinned preimages. Otherwise a commutator must map into $H'$. Every $w\in G'$ is a product of at most $c$ commutators, since $[a,b]^j=[a^j,b]$. Induction on the product confines the rows of $G'$ to $H'$. Applying the same argument to preimages confines the columns of $H'$ to $G'$. Summing gives $|G'|=|H'|$. Appendix~\ref{app:rescp-details} gives both derivations.
\end{proof}

\subsection{Gaussian elimination modulo \texorpdfstring{$p$}{p}}

For $0\le L\le7$, the condition $L\equiv1\pmod3$ allows $1,4,7$. The clause $(L\le1)\vee(L\ge4)$ rules out $2$ and $3$ together. One clause per gap, including the boundaries, suffices for any bounded form. Hirsch and Kojevnikov~\cite{HirschKojevnikov2006} give short proofs of Tseitin tautologies in a Gentzen-style extension of cutting planes. Raz and Tzameret~\cite{RazTzameret2008} study modular contradictions in resolution over linear equations. Our replay uses overlapping table rows and columns under one guard. Its cost is polynomial in the numerical bounds on the forms, which are polynomial in the table order since $p\le m$.

\begin{definition}[Width-$2$ gap-clause encoding of mod-$p$ congruences]\label{def:modp-encoding}
Let $L(X)=a_0+\sum_k a_k X_k$ be an integer affine form with $\ResCP$-derivable bounds $0\le L(X)\le M$. We move $a_0$ to the right of each inequality. For $b \in \{0, 1, \dots, p-1\}$, the \emph{gap-clause encoding} $\mathrm{Mod}_p(L \equiv b; M)$ consists of the at most $\lfloor M/p \rfloor + 2$ width-$2$ clauses
\[
  C_r(L, b) \coloneqq \bigl(L(X) \le b + rp\bigr) \;\vee\; \bigl(L(X) \ge b + (r+1)p\bigr)
  \qquad \bigl(-1 \le r \le \lfloor M/p \rfloor\bigr),
\]
where the left disjunct is omitted if $b + rp < 0$ and the right disjunct is omitted if $b + (r+1)p > M$.
\end{definition}

\begin{lemma}[Modular Gaussian elimination simulation in $\ResCP$]\label{lem:modp-sim}
Let $p$ be prime and let $S_1,\ldots,S_\tau$ cover the $N$ Boolean variables in $V_{\mathrm{var}}$, with $\sum_{v\in S_s}X_v=1$ for each $s$. Overlap is allowed. A common side clause $C$ contributes $|C|$ disjuncts and $\|C\|$ bits per line.
\begin{enumerate}[(a)]
\item \emph{Addition.} Two gap encodings for $L_i\equiv b_i$ with bounds $M_i$ yield the encoding for $L_1+L_2$ with residue $(b_1+b_2)\bmod p$ and bound $M_1+M_2$ in $O((1+M_1/p)(1+(M_1+M_2)/p))$ lines of width at most $5+|C|$.
  \item \emph{Reduction.} For $L=\sum_v a_v X_v$ with $0\le a_v\le M$, let $L_{\mathrm{red}}=\sum_v(a_v\bmod p)X_v$. From $\mathrm{Mod}_p(L\equiv b;M)$ derive $\mathrm{Mod}_p(L_{\mathrm{red}}\equiv b;(p-1)\tau)$ in $O(N(M/p+\tau)^2)$ lines of width at most $5+|C|$.
  \item \emph{Elimination.} Suppose $J$ gap encodings for $L_j\equiv b_j$ have reduced coefficients and upper bounds at most $(p-1)\tau$. Suppose further that $\gamma_j\in\{0,\ldots,p-1\}$ satisfy
  \[
    \sum_{j=1}^J \gamma_j L_j(X) \equiv 0 \pmod p \quad\text{(coefficientwise)}, \qquad \sum_{j=1}^J \gamma_j b_j \equiv 1 \pmod p.
  \]
  Then $\ResCP$ derives $\bot$ (or $C$ under side context $C$) in $O\bigl(J \cdot N \cdot \tau^2 \log p\bigr)$ lines, clause width $\le 5 + |C|$, integer coefficients bounded by $O(p\tau)$ outside $C$, and total clause bit-length $O\bigl(J \cdot N \cdot \tau^2 \log p \cdot (\|C\| + N \log(p\tau))\bigr)$.
\end{enumerate}
\end{lemma}
\begin{proof}
Each reduced form is bounded by $(p-1)\tau$. Sum the covering equalities scaled by $p-1$ and subtract surplus coefficients using $X_v\ge0$. This costs $O(N+\tau)$ lines.

\emph{(a) Addition.}
Fix one gap in the sum. Write $t=b_1+b_2+kp$ for its lower threshold, with the residue carry absorbed into $k$. Our goal is
\[
 \Delta=(L_1+L_2\le t)\vee(L_1+L_2\ge t+p).
\]
Weakening restores omitted boundary disjuncts. To remove an impossible disjunct, add the conflicting bound, divide the resulting $0\ge h$ by $h>0$ and eliminate $0\ge1$. The Boolean bounds give $0\ge-1$, so we may also relax any threshold.

Try the possible values $a_i=b_1+ip$ of $L_1$ in order. At step $i$ we have $\Delta\vee(L_1\ge a_i)$, initially by the lower boundary clause. An empty input clause already gives $\Delta$. If $L_1=a_i$, the gap we need for $L_2$ starts at $t-a_i$. The two input clauses are therefore
\[
 (L_1\le a_i)\vee(L_1\ge a_i+p),\qquad
 (L_2\le t-a_i)\vee(L_2\ge t-a_i+p).
\]
Gaps beyond the input range follow from the bounds. Add the upper bounds under the common side clause $\Delta\vee(L_1\ge a_i+p)\vee(L_2\ge t-a_i+p)$. The sum duplicates the first disjunct of $\Delta$. Now add $L_2\ge t-a_i+p$ to the induction bound $L_1\ge a_i$, keeping $\Delta\vee(L_1\ge a_i+p)$ on both lines. Their sum duplicates the other disjunct of $\Delta$. This leaves $\Delta\vee(L_1\ge a_{i+1})$.

For residues $1,2$ modulo $3$, take $0\le L_1\le4$ and $0\le L_2\le5$. Write $L=L_1+L_2$ and $\Delta=(L\le3)\vee(L\ge6)$. At $a_0=1$, adding $L_1\le1$ and $L_2\le2$ gives $L\le3$. The alternative $L_2\ge5$ gives $L\ge6$ with $L_1\ge1$. This leaves $\Delta\vee(L_1\ge4)$. At $a_1=4$, the bound $L_2\ge2$ gives $L\ge6$, leaving $\Delta$.

After $i=\lfloor M_1/p\rfloor$ the remaining alternative contradicts $L_1\le M_1$. Each of the $O(1+(M_1+M_2)/p)$ output gaps takes $O(1+M_1/p)$ lines. The widest line has the two disjuncts of $\Delta$, the two alternatives from the inputs and one inequality being added, plus $C$.

\emph{(b) Coefficient reduction.}
Write $a_v=a'_v+pq$ with $0\le a'_v<p$ and skip $q=0$. To remove $pqX_v$ from the current form $L$, add $Y=pq(1-X_v)$ and move the constant $pq$ to the right. The Boolean bounds give $0\le Y\le pq$ and the split scales to $(Y\le0)\vee(Y\ge pq)$. Relaxing the thresholds gives all $q$ gaps between $0$ and $pq$ in $O(1+q)$ lines.

Apply (a) with $Y$ first, so the sweep has only $q+1$ values. Gap $j+q$ for $Y+L$ becomes gap $j$ for $L-pqX_v$. Adding $pqX_v\ge0$ to $-L\ge-M$ preserves the upper bound. For the lower bound cache prefix sums of reduced terms and suffix sums of original terms in $O(N)$ lines total.

Each variable costs $O((1+q)(1+M/p+q))=O((1+M/p)^2)$ lines, including shifting and trimming. Finally use $0\le L_{\mathrm{red}}\le(p-1)\tau$ to trim the gaps or use $L_{\mathrm{red}}\le M$ to pad them. This visits $O(1+M/p+\tau)$ gaps, giving $O(N(M/p+\tau)^2)$ lines in all.

\emph{(c) Elimination.} Compute $\sum_j\gamma_j L_j$ by binary doubling and addition. Reduce after every addition, so the largest unreduced bound is $2(p-1)\tau$. The $O(J\log p)$ additions and reductions leave the zero form with residue $1$. Its lower boundary gives $0\ge1$ under $C$. Each line outside $C$ has at most five inequalities with $N$ densely indexed coefficients and thresholds of magnitude $O(p\tau)$, giving the stated cost for clause contents. Global line references are charged separately in Appendix~\ref{app:rescp-details}.
\end{proof}

\subsection{Quotient coordinates and intertwining equations}

For the remaining groups $G,H$, write $W=G'$, $W'=H'$, $V=G/W$ and $V'=H/W'$. Choose bases $e_j,e'_i$ for the quotients and $w_r,w'_k$ for the commutator subgroups, and lifts $\hat u,\hat v$ with $\hat0=1$. Let $B,C$ represent the commutator maps $\beta,\gamma$ in these bases.

For later use we recall why a solution of~\eqref{eq:pseudo-isometry} gives a group isomorphism even when the common radical is nonzero. The class-two identities make $x+y=xy[x,y]^{-1/2}$ an elementary abelian group law. A linear section of $G\to V$ identifies the group product with
\[
 (u,w)(v,z)=(u+v,w+z+\tfrac12\beta(u,v)).
\]
In these coordinates $(u,w)\mapsto(gu,Rw)$ preserves products precisely when $R\beta(u,v)=\gamma(gu,gv)$, as required.

A row reads the coordinates of an image and a column those of a preimage. Define
\[
  \bar\varphi_i(x; X) \coloneqq \sum_{h \in H} \coord_i(h W') \, X_{x,h}, \qquad
  \bar\varphi^{-1}_j(h; X) \coloneqq \sum_{a \in G} \coord_j(a W) \, X_{a,h},
\]
\[
  s_{ij}(X) \coloneqq \bar\varphi_i(\hat e_j; X), \qquad
  t_{ij}(X) \coloneqq \bar\varphi^{-1}_j(\hat e'_i; X),
\]
where $\coord_i(\cdot) \in \{0,\dots,p-1\}$ denotes the $i$-th coordinate in the fixed basis of $V'$ (resp.\ $V$). By the row and column bijection axioms, $0 \le s_{ij}(X), t_{ij}(X) \le p-1$.

\begin{lemma}[One-hot value pinning in $\ResCP$]\label{lem:onehot-pin}
Suppose the Boolean variables $(X_z)_{z\in\mathcal Z}$ sum to one. For $L(X)=\sum_{z\in\mathcal Z}a_zX_z$ with integer coefficients $0\le a_z\le a_{\max}$ and any $h\in\mathcal Z$, $\ResCP$ derives
\[
 L(X)-a_h\le a_{\max}(1-X_h),\qquad a_h-L(X)\le a_{\max}(1-X_h)
\]
in $O(|\mathcal Z|)$ lines. The split on $X_h$ then gives $(X_h\le0)\vee(L(X)\le a_h)$ and $(X_h\le0)\vee(L(X)\ge a_h)$.

\end{lemma}
\begin{proof}
The sum equality gives $L-a_h=\sum_{z\ne h}(a_z-a_h)X_z$. For either sign, bound each term by $a_{\max}X_z$ using nonnegativity and sum to $a_{\max}(1-X_h)$. Adding $a_{\max}X_h\ge a_{\max}$ under the split gives the two guarded bounds.
\end{proof}

\begin{lemma}[Original-variable linearity simulation]\label{lem:linearity-sim}
After \Cref{lem:graph-to-mul}(b), the table axioms yield the following gap encodings in polynomially many lines, with constant width for a single guard.
\begin{enumerate}[(a)]
  \item For $x\in\hat u W$ and $h\in\hat v W'$, the pin $x\mapsto h$ gives $Su=v$ and $T^\top v=u$. Explicitly, under $(X_{x,h}\le0)$ and with bound $d(p-1)$, we derive
  \[
    \Bigl(\sum_{j=1}^d u_j\, s_{ij}(X)\Bigr)_{\mathrm{red}} \equiv v_i \pmod p \quad\text{and}\quad \Bigl(\sum_{i=1}^d v_i\, t_{ij}(X)\Bigr)_{\mathrm{red}} \equiv u_j \pmod p
    \; (1 \le i,j \le d).
  \]
  \item Let $\lambda\in W^*$ and $\mu\in(W')^*$, with slices $B_\lambda=\lambda\circ\beta$, $C_\mu=\mu\circ\gamma$. Suppose $C_{\mathrm{ctx}}\vee(X_{w,w'}\le0)$ is available whenever $\lambda(w)\ne\mu(w')$. Under $C_{\mathrm{ctx}}$ we obtain $TB_\lambda=C_\mu S$. For each entry put
  \[
    L_{i,j,\lambda,\mu}(X) \coloneqq \sum_{\ell=1}^d \bigl((B_\lambda)_{\ell j} \bmod p\bigr)\, t_{i\ell}(X) + \sum_{\ell=1}^d \bigl(-(C_\mu)_{i\ell} \bmod p\bigr)\, s_{\ell j}(X)
  \]
with upper bound $M_{i,j}=2d(p-1)^2$. The conclusion is $\mathrm{Mod}_p((L_{i,j,\lambda,\mu})_{\mathrm{red}}\equiv0;2d(p-1))$.
\end{enumerate}
\end{lemma}
\begin{proof}
We read point coordinates from products of basis lifts and slice entries from commutators. In both cases we first evaluate the word on fixed images, then sum out the choices.
\emph{Quotient coordinates.}
Fix $i$ and put $Q(a)=\bar\varphi_i(a;X)$. For $z\in W$, subgroup preservation excludes every positive-weight term of $Q(z)$, so $Q(z)=0$. For any $a,b\in G$ we derive
\[
 Q(a)+Q(b)+(p-1)Q(ab)\equiv0\pmod p.
\]
Pin the images of $a,b$. Axiom (M2) fixes the image of $ab$, so \Cref{lem:onehot-pin} fixes all three integer values. Their weighted sum is a multiple of $p$ by additivity in $H/W'$. For each gap relax the appropriate bound and discharge both pins over all $m^2$ image pairs. Only then reduce this common equation and add it to the prefix. Each prefix needs at most two reductions.

Write $x=zf_1\cdots f_n$ with $z\in W$ and $u_j$ copies of $\hat e_j$ in basis order. In the sum of the $n\le d(p-1)$ product congruences each internal prefix occurs with coefficients $p-1$ and $1$. The endpoints contribute $Q(z)-Q(x)$ modulo $p$. Adding $(p-1)Q(z)\equiv0$ leaves
\[
 \Bigl(\sum_j u_js_{ij}+(p-1)Q(x)\Bigr)_{\mathrm{red}}\equiv0\pmod p.
\]
For $n=0$ this follows from $Q(z)=0$. Only now pin $x\mapsto h$. Adding $Q(x)\equiv v_i$ cancels the last term even when $x$ is a basis lift. We reduce after every addition by \Cref{lem:modp-sim}(a)--(b).

For $T^\top v=u$ read columns. Given $a\mapsto a'$ and $b\mapsto b'$, (M2) gives $X_{ab,a'b'}\ge1$. Applying \Cref{lem:onehot-pin} to column $a'b'$ fixes $\bar\varphi^{-1}_j(a'b';X)$ to the $j$th coordinate of $abW$. The same prefix calculation now runs in $H$.

\emph{Intertwining.}
Pin $a\mapsto\hat e'_i$ and $\hat e_j\mapsto h$. The first pin reads the coordinates of $aW$ into row $i$ of $T$, and the second reads those of $hW'$ into column $j$ of $S$. Evaluating the slices gives
\[
 (TB_\lambda)_{ij}=\lambda([a,\hat e_j]),\qquad
 (C_\mu S)_{ij}=\mu([\hat e'_i,h])\qquad\text{in }\F_p .
\]
Evaluating the commutator by \Cref{lem:graph-to-mul} gives $[a,\hat e_j]\mapsto[\hat e'_i,h]$. If the displayed values differ, the exclusion under $C_{\mathrm{ctx}}$ closes the branch. Otherwise \Cref{lem:onehot-pin} fixes the $2d$ coordinates in $O(dm)$ lines. Substitution fixes $L_{i,j,\lambda,\mu}$ to an integer congruent to the left value minus the right, hence to zero. As in (a), each of the $O(1+dp)$ gaps follows by relaxing one bound.

Discharge $h$ and then $a$ for each gap across the $m^2$ choices. On the $2d$ basis rows and columns we have $N\le2dm$ and $M_{i,j}/p\le2dp$. Thus \Cref{lem:modp-sim}(b) reduces the coefficients in $O(d^3p^2m)$ lines.
\end{proof}

\begin{example}[A forbidden pair over $\F_3$]\label{ex:forbidden-pair}
Complete the forms from \Cref{sec:intro} to two commutator maps on $\F_3^5$ with values in $\F_3^2$. Write $J_{ij}=e_i e_j^\top-e_j e_i^\top$ and take
\[
 B=(J_{12},J_\star),\qquad C=(J_{12}+J_{34},J_\star),\qquad J_\star=J_{23}+J_{45}.
\]
Both tuples are independent with zero common radical since $\ker J_\star=\langle e_1\rangle$. The first tuple contains a rank-two form, whereas every nonzero $aC_1+bJ_\star$ has rank four (the leading $4\times4$ determinant is $a^4$ for $a\ne0$, and $J_\star$ has rank four).

Under $C_R$ for $R=I$, pin $\hat e_3\mapsto\hat e'_1$, so $s_{13}=1$. Entry $(2,3)$ of $TB_1=C_1S$ gives $0\equiv-s_{13}\pmod3$ since column $3$ of $B_1$ vanishes and row $2$ of $C_1$ is $-e_1^\top$. The gap $(s_{13}\le0)\vee(s_{13}\ge3)$ and $s_{13}\le2$ force $s_{13}\le0$, contradicting the pin and leaving $C_R\vee(X_{\hat e_3,\hat e'_1}\le0)$. For arbitrary lifts use \Cref{lem:linearity-sim}(a).
\end{example}

\subsection{The Hall counting argument}

\begin{proof}[Proof of \Cref{thm:rescp}]
Apply \Cref{lem:graph-to-mul}(a) to obtain the table axioms. Part~(b) leaves groups with equal commutator rank. Derive \Cref{lem:linearity-sim}(a) once for all pairs $x,h$. These lines depend on neither $R$ nor the branch guard.

\paragraph*{Step 1. Images of a commutator basis.}
For each $w_r$, remove the forbidden images outside $W'$ from its row sum using \Cref{lem:graph-to-mul}(b). Branch on the remaining $p^c$ choices. A tuple $\mathbf z\in(W')^c$ has guard $C_{\mathbf z}=(\sum_r X_{w_r,z_r}\le c-1)$. If the $z_r$ are dependent, evaluate a nontrivial relation by (M2). It sends a nonidentity element of $W$ to $1_H$, contradicting column uniqueness in $O(p^c)$ lines. Otherwise $w_r\mapsto z_r$ defines $R\in\GL_c(\F_p)$.

Write $C_R=C_{\mathbf z}$, the single guard $G_P$ of \Cref{sec:encoding} for $P=\sum_r X_{w_r,z_r}$. Evaluating basis words pins every $w\mapsto R(w)$ and excludes the other images in $W'$ in $O(p^{2c})$ lines.

\paragraph*{Step 2. Forbidden pairs for fixed $R$.}
Put $\mu_r=\lambda_r\circ R^{-1}$ for each coordinate $\lambda_r$ of $W$. The pins from Step~1 exclude all mismatches of functional values. With $C_{\mathrm{ctx}}=C_R$, \Cref{lem:linearity-sim}(b) gives the $cd^2$ entries of $TB_r=C_r^{(R)}S$ once for the branch.

Since $B\not\simcong C^{(R)}$ by~\eqref{eq:pseudo-isometry}, \Cref{thm:hall-equiv} gives a component with a surplus on the left, possibly an isolated vertex. To find its left side $A$, solve~\eqref{eq:hall-edge} for all $p^{2d}\le m^2$ pairs and scan the components. Gaussian elimination also supplies a certificate of $0=1$ for each failed pair. This polynomial-time search uses only the matching criterion.

For every forbidden pair $(u, v) \in A \times (V' \setminus N(A))$, the $\F_p$-linear system
\[
  T B_r - C_r^{(R)} S = 0 \ (1 \le r \le c), \qquad Su = v, \qquad T^\top v = u
\]
is inconsistent. The stored certificate uses $J=cd^2+2d$ equations. For each $x\in\hat uW$ and $h\in\hat vW'$, use $C_R\vee(X_{x,h}\le0)$ as context. \Cref{lem:linearity-sim}(a) supplies the last two equations. Replaying the certificate by \Cref{lem:modp-sim}(c) on the $2d$ basis rows and columns ($N\le2dm$) leaves $C_R\vee(X_{x,h}\le0)$. At most $m^2$ pairs occur.

\paragraph*{Step 3. The Hall inequality and proof size.}
Write $\widetilde A,\widetilde N$ for the full preimages of $A,N(A)$. Sum the lower bounds on rows in $\widetilde A$, using the exclusions outside $\widetilde N$. Sum the upper bounds on columns in $\widetilde N$, using nonnegativity outside $\widetilde A$. Under $C_R$ this gives
\[
     p^c|A|\ \le\
      \sum_{x\in\widetilde A,\ h\in\widetilde N} X_{x,h}
       \ \le\ p^c|N(A)|.
\]
Each coset has size $p^c$. Subtraction gives $0\ge p^c(|A|-|N(A)|)>0$, so division and contradiction elimination yield $C_R$. This count costs $O(m^2)$ lines.

Discharging a prefix costs a constant number of additions per child once its partition is available. The tree has $O(p^{c^2})$ edges.

\paragraph*{Sharing the coordinate equations.}
Each of the $2dm$ coordinate words needs at most $m$ prefix steps. Discharging the image pairs first leaves at most two $O(m^4)$-line reductions per step. The final addition and reduction for each image use at most $d+1$ rows or columns.

\begin{center}
\small
\begin{tabular}{@{}lll@{}}
\toprule
Operation & Repetitions & Total lines\\
\midrule
Coordinate words & $2dm$ & $O(dm^6)$ once\\
Point specializations & $2dm^2$ & $O(d^4m^3)$ once\\
Slice entries and elimination & $cd^2$ entries, $\le m^2$ pairs & $O(m^5)$ per action\\
\bottomrule
\end{tabular}
\end{center}
Including preprocessing, this gives $O(m^7+p^{c^2}m^5)$ lines of $O(m^2\log m)$ bits each. Including the extra steps of \Cref{thm:unbounded-c} gives $O(m^7)$ lines per leaf (\Cref{tab:proof-costs}).

\paragraph*{Generating the proof from the tables.}
Find $p$ by trial division and check the group laws, exponent and class (\Cref{lem:graph-to-mul}). Scan commutators, retaining each outside the current span and listing its $p$ translates of the span. Repeat in the quotient to obtain coordinates and evaluate basis commutators for $B,C$. A depth-first traversal with elimination and component search at each node takes $p^{c^2}m^{O(1)}$ time including output (Appendix~\ref{app:rescp-details}).
\end{proof}

\paragraph*{Counting beyond centralizer sizes.}
For a quotient vector $u$, put $\rho(u)=\rank(\beta(u,-))$. Its lifts have centralizer index $p^{\rho(u)}$. On an edge we have $C_i^{(R)}v=TB_i u$ and, by transposition, $B_i u=S^\top C_i^{(R)}v$. Taking spans gives $\rho(u)=\rho(v)$. In \Cref{prop:orthogonal-deficit} these ranks agree even under the identity pairing, but the two point equations together force a finer count.

\begin{theorem}[Counting versus restricted resolution]\label{thm:separation}
Fix an odd prime $p$. For the groups of \Cref{prop:orthogonal-deficit} with $k=12n$, $n\ge2$, the centralizer size distributions agree. The direct CNF for their marked graphs has polynomial-size $\ResCP$ refutations of clause width at most $11$. On the same clauses, tree-like resolution needs $m^{\Omega(\log m)}$ leaves and negative hyper-resolution needs $m^{\Omega(\log m)}$ distinct negative lines, even with reuse.

The same lower bounds hold for a second family with $c=2$ and centers of order $p^2$, for which ordinary cutting planes has polynomial-size refutations.
\end{theorem}

Here (G2) uses totality clauses, pairwise exclusions and identity units. For $c=3$, \Cref{thm:rescp} uses a constant number of actions. The lower bounds count extensions of partial isometries (Appendix~\ref{app:resolution}). See \cite{ToranWorz2022,JeavonsPetke2012} for the systems.

\section{Refutations for unbounded commutator rank}
\label{sec:unbounded-c}

When the deficit depends on $R$, we can save branches by recovering $R$ from a few images as in~(i) or by restricting the quotient map first as in~(ii).

\begin{theorem}[Field operators and small intertwining spaces]\label{thm:unbounded-c}
Let $G_B,G_C$ be nonisomorphic groups of class two, odd prime exponent $p$ and order $m=p^{d+c}$. Write $W=G_B'$, $V=G_B/W$ with dimensions $c,d$, and use primes for $G_C$. A deterministic algorithm constructs $\ResCP$ refutations of $\Gamma(G_B)\cong\Gamma(G_C)$ in the original variables, with clause width at most $11$ and $O(\log m)$-bit coefficients. For each $b$ below, construction time and bit-length are $p^b m^{O(1)}$ given the tables.
\begin{enumerate}[(i)]
  \item \emph{Field operators.} Suppose $\beta$ is bilinear over a finite extension $K/\F_p$, with $k_W=\dim_K W$. If $\sum_j\beta(V,b_j)=W$ for some $b_1,\ldots,b_t\in V$, take $b=2td+ck_W$.
  \item \emph{Small intertwining spaces.} Choose $r\ge0$ functionals $\lambda_i\in W^*$ and put $B_{\lambda_i}=\lambda_i\circ\beta$. Let
  \[
    \mathcal I_B=\{(S,T)\in M_d(\F_p)^2:TB_{\lambda_i}=B_{\lambda_i}S\ \text{for all }i\},\qquad \delta_S=\dim_{\F_p}\operatorname{pr}_S\mathcal I_B.
  \]
Take $b=rc+\delta_S$. The empty list gives $b=d^2$.
\end{enumerate}
\end{theorem}

Brooksbank et al.~\cite[Algorithm~2]{BrooksbankLiQiaoWilson2020} enumerate adjoint pairs. In (ii) we first test the chosen slices for a Hall deficit, then branch only on $S$ if they pass.

If $a$ is the common radical dimension and $\delta=\dim\mathcal I_B$, then $\delta_S=\delta-da$. Indeed, the kernel consists of pairs $(0,T)$ with $T$ vanishing on $\sum_i\im B_{\lambda_i}$, the annihilator of the radical. Conversely any $S$ mapping into the radical works with $T=0$, so $da\le\delta_S$ and $\delta\le2\delta_S$. Projection saves a factor $p^{da}$. Both proofs first apply \Cref{lem:graph-to-mul} to match the derived subgroups.

\subsection{Field operators in the centroid}

The centroid $\mathcal C(\beta)$ of $\beta$ consists of pairs of $\F_p$-linear maps $\phi$ on $V$ and $\psi$ on $W$ with $\beta(\phi x,y)=\beta(x,\phi y)=\psi\beta(x,y)$. In part~(i) scalar multiplication by each element of $K$ gives such a pair. The Suzuki groups have centroid $\F_p$ and use part~(ii).

Write $K=\F_p[\xi]$ with $[K:\F_p]=k$, so $c=k\cdot k_W$. The anchors $b_j$ give a surjection
\[
 \Psi_B:V^t\to W,\qquad (x_1,\ldots,x_t)\mapsto\sum_j\beta(x_j,b_j).
\]
Since the commutators span $W$, we can take $k_W$ basis values $\beta(x_j,b_j)$ over $K$ and use their second arguments as anchors. Discarding redundant anchors gives $t\le c$.

\begin{proof}[Proof of \Cref{thm:unbounded-c}(i)]
To determine the image of $\xi w$ from that of $w$, we need the action of $\xi$ on the target. We recover it from the quotient images $b'_j,c'_j$ of $b_j,\xi b_j$. Partition each lift's row by the $p^d$ cosets of $W'$. These $2t$ choices give $p^{2td}$ branches. We suppress their common guard.

\paragraph*{Recovering the target operator.}
Define $\Psi_C:(V')^t\to W'$ by $\Psi_C(x')=\sum_j\gamma(x'_j,b'_j)$. Suppose its image is proper. For each $w\in W$ choose $x$ with $\Psi_B(x)=w$. For each $j$ sum over the images of $\hat x_j$ and the allowed images of $\hat b_j$. Evaluating the commutator excludes each image outside $\im\Psi_C$ in $O(m^2)$ lines. Since $\im\Psi_C$ is a subgroup, the prefix induction of \Cref{lem:graph-to-mul}(b) confines the product $w$ to $\im\Psi_C$ in $O(tm^4)$ lines per $w$. Counting gives the contradiction $|W|\le|\im\Psi_C|<|W'|$.

Otherwise choose a linear right inverse $\sigma=(\sigma_1,\ldots,\sigma_t)$ of $\Psi_C$ and define the target operator $\Phi'\colon W'\to W'$ by
\[
 \Phi'(w')=\sum_j\gamma(\sigma_j(w'),c'_j).
\]
To see why any section works, suppose an isomorphism in this branch induces $R$ on $W$. The section decomposes $w'$ into commutators with the $b'_j$. Replacing each $b'_j$ by $c'_j$ multiplies the corresponding source commutator by $\xi$, so $\Phi'(w')=R(\xi R^{-1}w')$. We derive this constraint directly from the table axioms.

\paragraph*{Propagation.}
Fix $w'\in W'$ and put $u'_r=\gamma(\sigma_r(w'),b'_r)$ and $y'_r=\gamma(\sigma_r(w'),c'_r)$. Under the pin $a\mapsto\widehat{\sigma_r(w')}$, evaluating the two commutators over the pinned anchor cosets gives
\[
 [a,\hat b_r]\mapsto u'_r,\qquad [a,\widehat{\xi b_r}]\mapsto y'_r.
\]
The second source element is $\xi$ times the first. If $z\mapsto u'_r$, column uniqueness forces $z=[a,\hat b_r]$. Summing out $a$ yields $z\mapsto u'_r\Rightarrow \xi z\mapsto y'_r$ in $O(m^2)$ lines per $z$.

Write $U'_s=\sum_{r\le s}u'_r$ and $Y'_s=\sum_{r\le s}y'_r$. To show that $z\mapsto U'_s$ forces $\xi z\mapsto Y'_s$, choose the preimage $z_2\in W$ of $u'_s$. The inverse and product rules give $z-z_2\mapsto U'_{s-1}$. By induction $\xi(z-z_2)$ maps to $Y'_{s-1}$, while the single-summand case sends $\xi z_2$ to $y'_s$. Adding by (M2) and discharging $z_2$ costs $O(m^2)$ lines per step for fixed $z$. Since $U'_t=w'$ and $Y'_t=\Phi'(w')$, we obtain
\[
  (X_{w, w'} \le 0) \;\vee\; (X_{\xi w, \Phi'(w')} \ge 1) \qquad (\forall w \in W,\ w' \in W').
\]

\paragraph*{Completing the basis.}
Choose the images of a $K$-basis $w_1,\ldots,w_{k_W}$ of $W$ in $p^{ck_W}$ ways. Iteration pins $\xi^j w_i\mapsto (\Phi')^j(R(w_i))$ for $0\le j<k$, determining $R$ on an $\F_p$-basis. The proof of \Cref{thm:rescp} closes singular choices by a dependence and invertible choices by a Hall count. The two choices together give $p^{2td+ck_W}$ branches.
\end{proof}

\begin{example}[Field-operator family with growing $c$]\label{ex:field-op}
Use the tuples of \Cref{ex:forbidden-pair} over $K=\F_{p^k}$, $k\ge2$. Every $\F_p$-slice is the trace of a $K$-linear combination. Trace duality multiplies its rank by $k$, so the minimum nonzero ranks are $2k$ and $4k$. Here $m=p^{7k}$ and $k_W=2$. Since $\beta_B(x,e_2)=(x_1,-x_3)$ covers $K^2$, one anchor gives $p^{14k}=m^2$ branches and $O(m^{11}\log m)$ bits. Direct enumeration in \Cref{thm:rescp} takes $p^{c^2}=p^{4k^2}=m^{4k/7}$ branches, superpolynomial as $k$ grows.
\end{example}

\subsection{Small intertwining spaces}\label{sec:suzuki-count}

\begin{proof}[Proof of \Cref{thm:unbounded-c}(ii)]
A putative commutator action $R$ would transport $\lambda_i$ to $\mu_i=\lambda_i\circ R^{-1}$. We branch directly on these functionals. Passing to a basis of the span of the $\lambda_i$ preserves $\mathcal I_B$, so take $r\le c$. For $r=0$ take $\mathcal I=M_d(\F_p)^2$ and go straight to choosing entries of $S$, with no transport guard.

\paragraph*{Transporting the slices.}
Fix a basis $w'_1,\ldots,w'_c$ of $W'$. Partition the restricted column of $w'_k$ by $\lambda_i$, using
\[
 Y_{i,k,a}=\sum_{w\in W:\lambda_i(w)=a} X_{w,w'_k},
 \qquad \sum_{a\in\F_p}Y_{i,k,a}=1 .
\]
The $p^{rc}$ choices $\mu_i(w'_k)=a_{i,k}$ have guards $C_\mu=(\sum_{i,k}Y_{i,k,a_{i,k}}\le rc-1)$. Column uniqueness excludes all preimages with the wrong functional value.

Propagate these exclusions along a Cayley spanning tree of $W'$. For a step $u'+v'$, pin the preimages $a,b$ of the summands. The stored exclusions either close the case or give $\lambda_i(a+b)=\mu_i(u'+v')$. By (M2) and column uniqueness, $a+b$ is the only preimage of the sum. Discharge both pins. After at most $m$ vertices, \Cref{lem:linearity-sim}(b) gives all $rd^2$ entries of $TB_{\lambda_i}=C_{\mu_i}S$.

\paragraph*{Determining the quotient map.}
For incongruent slices, Steps~2--3 of the proof of \Cref{thm:rescp} give $C_\mu$. Otherwise let $g_0^\top C_{\mu_i}g_0=B_{\lambda_i}$ for all $i$. The map
\[
 (S,T)\longmapsto(g_0^{-1}S,g_0^\top T)
\]
identifies the solution space $\mathcal I$ of $TB_{\lambda_i}=C_{\mu_i}S$ with $\mathcal I_B$. Its first coordinate depends invertibly on $S$ alone. Hence $\dim\operatorname{pr}_S\mathcal I=\delta_S$. Choose $\delta_S$ entries of $S$ giving coordinates on this projection.

Each chosen entry is a form $L=\sum_z a_zX_z$ on one row. Partition the row by coefficient using $Y_b=\sum_{a_z=b}X_z$. Pinning $Y_b$ gives $L=b$ and its gaps. The $p^{\delta_S}$ assignments use one guard $C_{\mu,\pi}$ each, with $rc+\delta_S$ pins, coefficients at most $rc+\delta_S$ and support at most $(rc+\delta_S)m$.

Each assignment fixes a unique $S^*$, leaving $T$ free to vary. For $x\in\hat uW$ and $h\in\hat vW'$ with $v\ne S^*u$, the pin $x\mapsto h$ gives $Su=v$ by \Cref{lem:linearity-sim}(a). No pair $(S,T)$ satisfies this equation together with the slice equations and pinned entries. Applying \Cref{lem:modp-sim}(c) to the full system gives $C_{\mu,\pi}\vee(X_{x,h}\le0)$. Thus the coset of $u$ must map into that of $S^*u$.

\paragraph*{Testing the full commutator map.}
If $0\ne u\in\ker S^*$, the disjoint cosets $W,\hat uW$ must both map into $W'$. Counting gives $2p^c\le p^c$.

If $S^*$ is invertible, choose $c$ pairs whose $\beta$-values form a basis of $W$. Sending those values to the corresponding $\gamma$-values under $S^*$ defines a linear map $W\to W'$. If it respected every pair it would be surjective, since the target commutators span $W'$, and~\eqref{eq:pseudo-isometry} would give an isomorphism. One further pair therefore supplies a relation on at most $c+1$ pairs with
\[
 \sum_\ell\alpha_\ell\beta(x_\ell,y_\ell)=0,\qquad
 \sum_\ell\alpha_\ell\gamma(S^*x_\ell,S^*y_\ell)=z'\ne0 .
\]
Sum over the allowed images of $\hat x_\ell,\hat y_\ell$. Centrality of $W'$ makes their commutator independent of the representatives. Evaluating the product of commutator powers by (M2) sends the identity to $z'$, contradicting (M1). There are at most $p^{rc+\delta_S}$ branches, each of polynomial cost by \Cref{tab:proof-costs}.
\end{proof}

\paragraph*{Two slices in the Suzuki family.}
Let $V=W=L=\F_{p^d}$ with $d\ge5$ odd. The nonisomorphic Type-A Suzuki groups of \Cref{prop:frobenius} have commutator maps $\beta_s(x,y)=xy^{p^s}-x^{p^s}y$ for $s=1,2$. Select the trace slices of $\beta_s$ and $\alpha\beta_s$ for a generator $\alpha$ of $L/\F_p$.

Over $\overline{\F}_p$ the $d$ embeddings of $L$ form a cycle under $p^s$-Frobenius. The pencil at $[a:b]$ weights its edges by $a+b\alpha_j$ for distinct conjugates $\alpha_j$. At most one edge vanishes. Deleting an endpoint of that edge, or any vertex if none vanishes, leaves an even path with a unique perfect matching of nonzero weight. Hence the rank is $d-1$ everywhere. A regular block would lose rank somewhere on this projective line, so there is just one singular Kronecker block.

Its two shifts $[I_k\;0]$ and $[0\;I_k]$, $d=2k+1$, force two scalar diagonal blocks and one free $(k+1)\times k$ Hankel block in $S$ (\Cref{prop:frobenius}(c)). The $2k$ antidiagonals give $\delta_S=2+2k=d+1$. For prime $d$ every independent target pair passes the Hall test. Testing the remaining maps against all commutators costs $O(p^{3d+1}m^9\log m)\subseteq O(m^{11}\log m)$ bits for $m=p^{2d}$.

\subsection{Finding the auxiliary data from the tables}
To implement \Cref{thm:unbounded-c} from the tables alone, we must find suitable slices or an operator on $W$ within the same time bound. For $b=0,\ldots,\min(c^2,d^2)-1$ in order, run the two searches below until one succeeds.

\paragraph*{Choosing slices.}
For $0\le r\le c$ with $rc\le b$, try all $p^{rc}$ source lists. Project a basis of $\mathcal I_B$ onto its $S$ entries and test whether its rank $\delta_S$ satisfies $rc+\delta_S\le b$.

Fix the first successful list. For each target list, test congruence by \Cref{thm:hall-equiv}. If it holds, select independent $S$-rows from a basis matrix of $\mathcal I$ by elimination, without computing $g_0$. For each assignment solve for $S^*$ and, if invertible, scan $V^2$ for a failed relation.

\paragraph*{Recovering an operator.}
Try $1\le t,k_W\le c$ with $k_W\mid c$ and $2td+ck_W\le b$. For each of the $p^{2td+ck_W}$ lists of $t$ pairs $(b_j,\tilde b_j)\in V^2$ and $k_W$ seeds $w_i\in W$, check that $\Psi_B$ is onto. Solve $\Phi\beta(x,b_j)=\beta(x,\tilde b_j)$ for all basis vectors $x$ and all $j$. Surjectivity determines the linear operator $\Phi$ uniquely if it exists. Accept if the $\Phi^a w_i$ for $0\le a<c/k_W$ form a basis. Propagation uses only these identities, with $\Phi z$ in place of $\xi z$. In (i), $\tilde b_j=\xi b_j$ and a $K$-basis of seeds pass the test.

If both searches fail, set $b=\min(c^2,d^2)$ and use the cheaper of \Cref{thm:rescp} and (ii) with $r=0$. Each source list costs $\poly(m)$ to test, so $\sum_{j=0}^b p^j\le2p^b$ gives $p^b m^{O(1)}$ time in all.

\subsection{Random alternating tuples}

\begin{corollary}[Average-case polynomial-size $\ResCP$ refutations for unbounded $c$]\label{cor:avg-case}
Fix an odd prime $p$. As $d\to\infty$, let $20\le c\le\binom d2$ and sample $B$ uniformly among independent ordered $c$-tuples in $\mathrm{Alt}_d(\F_p)$. With probability at least $1-p^{-\Omega(d\lfloor c/20\rfloor)}$, $Z(G_B)=G_B'$ and \Cref{thm:unbounded-c} gives polynomial-time construction of refutations of bit-length $p^{20c+d}m^{O(1)}$ against every nonisomorphic class-two group of exponent $p$ and order $m=p^{d+c}$.
\end{corollary}
\begin{proof}
First sample the forms independently with replacement. Brooksbank et al.~\cite[Theorem~5]{BrooksbankLiQiaoWilson2020} bound the exceptional fraction in the Cartesian power $\mathrm{Alt}_d(\F_q)^{20}$ by $q^{-\Omega(d)}$. Outside it $|\mathrm{Adj}|\le q^d$. This gives the sufficient block size $20$ before conditioning on linear independence. For $q=p$ the adjoint equations $PB_i=B_iQ$ identify $(P,Q)=(T,S)$, so $|\mathrm{Adj}|=p^\delta$. The $\ell=\lfloor c/20\rfloor$ disjoint blocks fail simultaneously with probability at most $p^{-\eta d\ell}$ for some $\eta>0$ and all large $d$.

For $N_{\mathrm{alt}}=\binom d2$, the probability of linear independence is $\prod_{j=0}^{c-1}(1-p^{j-N_{\mathrm{alt}}})\ge1-\sum_{i=1}^{N_{\mathrm{alt}}}p^{-i}\ge1/2$. Conditioning thus gives failure probability at most $2p^{-\eta d\ell}\le p^{-\eta d\ell/2}$ for large $d$.

In a good block a common radical vector $u\ne0$ would give $d$ independent pairs $(S,0)$ with image in $\F_pu$, in addition to $(I_d,I_d)$. Thus the radical vanishes. The images of the alternating matrices then span the space, so $TB_i=0$ for every $i$ forces $T=0$. Projection onto $S$ is injective and $\delta_S=\delta\le d$. The same block works for every target by \Cref{thm:unbounded-c}(ii). The $p^{20c+d}\le m^{20}$ branches cost $O(m^{29}\log m)$ bits in all.
\end{proof}

\section{Conclusion and open problems}
\label{sec:conclusion}

For the six-cycle and two triangles, matching vertices of equal degree misses the obstruction. In our groups, once the action on $G'$ is fixed, the linear test preserves the counts needed for congruence. The remaining cost lies in finding these counts and choosing the action.

\begin{enumerate}
\item \emph{Class sizes.} Can we compute both sizes of an $\equiv_E$-class without enumerating $q^d$ vectors, and use them to shorten refutations?
\item \emph{Partial actions.} Can fixing $R$ on a suitable $o(c)$-dimensional subspace rule out perfect matchings in the union over extensions for nonisomorphic groups (\Cref{prop:varying})?
\item \emph{Proof size.} Does the lower bound in \Cref{thm:separation} extend to unrestricted DAG resolution? Can $\ResCP$ simulate the Frattini-class-two algorithm in $m^{\widetilde O(\sqrt{\log m})}$ bits? Do all class-two groups of odd prime exponent have polynomial-size $\ResCP$ refutations? Can a polynomial upper bound coexist with unbounded Sherali--Adams rank or $\WL$ dimension?
\item \emph{Characteristic two.} Is there a matching characterization for quadratic forms over $\F_{2^e}$?
\end{enumerate}

\section*{Use of generative AI}
The authors formulated the research problem and provided the initial mathematical ideas. The bidirectional Hall characterization emerged through interaction with our agentic research framework, which incorporates Gemini Neon and GPT Astra. The agents developed the proofs, checked the mathematical arguments, and drafted the manuscript. Astra formalized the matching equivalence in Lean. Codex contributed \Cref{prop:varying,thm:separation} and extended the formalization. The authors verified the arguments and take full responsibility for the paper.

\paragraph*{Artifacts.} Code is available at \url{https://github.com/Minkow/BidirectionalHall}.

\bibliographystyle{plainurl}
\bibliography{references}

\clearpage
\appendix

\section{\texorpdfstring{$\ResCP$}{Res(CP)} derivations and proof size}
\label{app:rescp-details}

\newcounter{appendixcosttable}
\begin{table}[t]
\makeatletter\let\c@table\c@appendixcosttable\makeatother
\renewcommand{\thetable}{A.\arabic{appendixcosttable}}
\renewcommand{\theHtable}{cost.\arabic{appendixcosttable}}
\small\centering
\caption{Proof-size accounting in the original variables. Bounds count lines, including binary additions; $K$ bounds coefficient and threshold magnitudes.}\label{tab:proof-costs}
\begin{tabularx}{\linewidth}{@{}X c l l@{}}
\toprule
Input $\longrightarrow$ output & Width & $K$ up to $O(\cdot)$ & Lines up to $O(\cdot)$\\
\midrule
Graph axioms $\to$ table axioms & $3$ & $1$ & $m^5$\\
Two gap encodings $\to$ sum & $5+w$ & $H+M_1+M_2+p$ & $(1+M_1/p)(1+(M_1+M_2)/p)$\\
Gaps $\to$ reduced coefficients & $5+w$ & $M+p\tau$ & $N(M/p+\tau)^2$\\
$J$ rows and certificate $\to$ conflict & $5+w$ & $p\tau$ & $JN\tau^2\log p$\\
One pin $\to$ coordinate value & $2+w$ & $1+a_{\max}$ & $|\mathcal Z|$\\
Table axioms $\to$ one coordinate word & $\le7$ & $m^4$ & $m^5$\\
Word and pin $\to$ point coordinate & $\le7$ & $m^4$ & $md^3$\\
$k$ pins $\to$ guarded pins & $2$ & $1+k$ & $1+k$\\
$n$ child clauses $\to$ parent & $2+|\Delta|$ & $1+k$ & $(1+|\Delta|)(1+n)$\\
Excluded pairs $\to$ Hall conflict & $2$ & $m$ & $m^2$\\
Fixed $R$ after sharing $\to$ conflict & $\le11$ & $m^4$ & $m^5$\\
General branch $\to$ conflict & $\le11$ & $m^4$ & $m^7$\\
\bottomrule
\end{tabularx}
\end{table}
In \Cref{tab:proof-costs}, $w$ counts existing side literals. Take the maximum of $K$ and the magnitudes in these literals and any output clause $\Delta$. For addition $H$ bounds input coefficients and constants. Other parameters follow \Cref{lem:modp-sim,lem:onehot-pin}. Pinning and discharge start from fibre bounds and partition sums, obtained by adding table bounds. A guard has at most $c$, $2t+k_W$ or $rc+\delta_S$ pins, with $t,r\le c$ and $\delta_S\le d^2$.

\subsection{Branching and line counts}
\begin{lemma}[Combining guarded branches]\label{lem:guard-tree}
At depth $k$ let $P=Y_1+\cdots+Y_k$ with unconditional bounds $Y_i\le1$. Write $G_P=(P\le k-1)$. Suppose a node has $b$ children with sums $P+Z_j$, where $Z_j\le1$ holds unconditionally and $G_P\vee(\sum_jZ_j\ge1)$ is available. Suppose local derivations before adding the current guard have width at most $w$, and imported and returned conclusions have at most $s$ literals besides their guard. For $w\ge1$ the tree can be combined at width
\[
  \max\{w+1,s+2,2\}.
\]
At this node pin recovery costs $O(k+1)$ lines, each import costs one cut after recovery, and returning a common conclusion costs $O((s+1)(b+1))$ lines. The costs exclude constructing partition bounds. Local inputs and splits have width at most $w$.
\end{lemma}
\begin{proof}
For $P_i=\sum_{j\le i}Y_j$ cache $P_i\le i$ and $P-P_i\le k-i$ by forward and backward addition. Under $G_P$ the split gives $P\ge k$. Add the negated suffix to obtain $P_i\ge i$, then subtract the upper bound for $P_{i-1}$ to recover $Y_i\ge1$. Cut $G_P\vee(P_i\ge i)$ against any ancestor line $G_{P_i}\vee\Delta$. This gives $G_P\vee\Delta$ without carrying the ancestor guard into the calculation. Overlap of the supports of the $Y_j$ does not affect subtraction.

Weaken local inputs and splits by $G_P$ and keep this one side literal through each inference. For the return step write the common conclusion as $\Delta$. Weaken the two lines
\[
 G_P\vee(P\ge k),\qquad \Delta\vee(P+Z_j\le k)
\]
to the common side clause $G_P\vee\Delta$ and add. Each child thus gives $Z_j\le0$ under the same side clause. Sum these lines and add the partition lower bound, weakened by $\Delta$. Dropping $0\ge1$ gives the parent line. Each weakening adds one literal per step. The widened premises have at most $s+2$ literals. Induction from the leaves proves the bound at arbitrary depth. At the root $G_0$ is $0\ge1$ and drops. For the empty prefix use the trivial bound $0\ge0$.
\end{proof}

\paragraph*{Local widths.}
For a restricted partition the upper bounds are unconditional by (M1) and nonnegativity of omitted terms. Only the lower bound may require the parent guard. The table below counts temporary pins separately from active inequalities. In each row the active count includes the result of the operation.
\begin{center}\small
\begin{tabular}{@{}lcc@{}}
\toprule
Operation & Temporary pins & Active inequalities\\
\midrule
Evaluate a failed law & 3 & 3\\
Multiply a prefix & 2 & 3\\
Test an intertwining entry & 2 & 3\\
Propagate a commutator sum & $1+2+2$ & 3\\
Add or reduce gaps after local discharge & 1 & 5\\
\bottomrule
\end{tabular}
\end{center}
In \Cref{lem:linearity-sim}(a), multiplication uses two image pins and three active inequalities. Both pins are discharged before reduction. Only the final specialization carries a point pin, so even with a branch guard the width is at most $1+\max\{2+3,1+5\}=7$. A shared point gap used under $C_R$ needs just one weakening.

For the full branch, two cuts with (M2) evaluate a product, and a cached row or column exclusion detects conflicting outputs. In propagation the five pins specify a proposed value, two factor values and two inputs of a commutator. We discharge the last two before the next factor. Each discharge sums under the remaining pins, keeping at most two gap literals and one summand. Even allowing five temporary pins together with five active inequalities gives $w\le10$. Imported implications, gaps and conflicts have $s\le2$, so \Cref{lem:guard-tree} gives width at most $11$.

\paragraph*{Counting lines.}
The point equations depend only on the two tables. We count their derivation once and charge each branch only for the slice equations, their consequences at failed pairs, and the final sums. Each binary operation costs a bounded number of lines including weakenings. As in \Cref{lem:modp-sim}, $N$ counts the distinct variables, $\tau$ the covering rows and columns, and $J$ the equations in a certificate. The parameter $M$ bounds the current nonnegative form.

\emph{Table consequences.} The graph simulation costs $O(m^5)$ lines. There are at most $2m^3$ pairwise row and column conflicts, each obtained in $O(m)$ lines, and $m^2$ inverse implications with at most $m$ trials each. The failed-law test has at most $m^3$ input assignments and $O(m)$ word steps per assignment. With the cached implications, a product or commutator of pinned inputs takes a bounded number of cuts. For each direction of subgroup preservation there are at most $m$ words, $m$ prefixes per word and $m$ wrong outputs per prefix. An exclusion for a product has at most $m^2$ pairs of factor images to consider. The exclusions for individual commutators have the same bound and can be shared among prefixes. Summing over the pairs costs $O(m^2)$ lines. This gives $O(m^5)$ trials, or $O(m^7)$ lines even allowing $O(m^2)$ work per trial.

\emph{One point coordinate, \Cref{lem:linearity-sim}(a).}
Use the full rows of the prefix products (columns in the reverse direction). There are at most $m$ of either kind, hence $N\le m^2$ and $\tau\le 2m$. The word has at most $d(p-1)\le p^d-1\le m$ steps by the binomial theorem. At one step the three coefficients on the coordinate forms are $1,1,p-1$, so the sum is bounded by $(p+1)(p-1)$. For each of $m^2$ image pairs, pinning the three values takes $O(m)$ lines and relaxing to the $O(1+p)$ gaps takes $O(m)$ more. Discharge costs $O(m^2)$ per gap. A zero coordinate on a subgroup element follows by adding at most $m$ exclusions. These operations cost $O(m^3)$ per step.

After discharging the two image pins, reduce the product equation, add it to the reduced prefix equation and reduce again. The unreduced bound is at most $2(p-1)\tau+(p+1)(p-1)$ with $\tau\le2m$. Thus $M/p+\tau=O(m)$, and \Cref{lem:modp-sim}(a)--(b) costs $O(m^2)$ lines per addition and $O(m^4)$ per reduction. These operations act on the common conclusion of all image pairs. Over the whole word this costs $O(m^5)$ lines. The reduced word uses only the $d$ basis rows and the row of $x$. Tighten its bound to $(d+1)(p-1)$ using these row sums and nonnegativity, trimming the gaps in $O(m^2)$ lines.

For each choice of $h$, \Cref{lem:onehot-pin} fixes $Q(x)$ in $O(m)$ lines. Adding its gaps to the word and reducing now uses $N\le(d+1)m$, $\tau\le d+1$ and $M/p\le d+2$, hence $O(md^3)$ lines. If the row of $x$ coincides with a basis row, reduce the combined coefficient on each variable. Otherwise its coefficients vanish after reduction. In both cases the $d$ basis rows give the final bound $d(p-1)$. The column calculation is identical. All $2dm$ words and $2dm^2$ specializations precede branching.

\emph{One slice entry, \Cref{lem:linearity-sim}(b).}
Since $dp\le p^d\le m$, the bound $M=2d(p-1)^2$ again gives $M/p+\tau=O(m)$. For each of the $m^2$ image pairs we use a commutator, $2d$ one-hot readings of length $m$ and $O(1+dp)$ gaps. This takes $O(m^4)$ lines altogether, including discharge and one reduction. A pivot needs only a single row. Exclude the terms outside its chosen fibre and sum the weighted bounds in $O(m^2)$ lines.

\emph{Elimination and counting.}
The $cd^2$ slice entries and at most $d^2$ pivots cost $O(m^4cd^2+m^2d^2)=O(m^5)$ lines per leaf. Importing the cached point equations costs $O(d^2m^2)$ lines since each of the $2d$ coordinates has $O(d)$ gaps per pair. For a failed pair, pad the final encodings to $(p-1)2d$ using their upper bounds. The certificate has $J\le cd^2+2d+d^2$ equations on $N\le m^2$ variables covered by $\tau\le2d$ rows and columns. As $c,d,\log p=O(\log m)$, \Cref{lem:modp-sim}(c) costs $O(m^2\log^6 m)=O(m^3)$ lines per pair. At most $m^2$ pairs need certificates. The two Hall sums then use $O(m^2)$ lines.

\emph{Other branch costs.}
In \Cref{thm:unbounded-c}(i) a trial specifies a target value, an anchor, a source value and two images. In propagation replace the anchor by a prefix and try one preimage. In part~(ii) a trial specifies a functional, a target value, a wrong preimage and two factor preimages. Each list has at most $m^5$ choices. Testing a failed relation takes at most $m+1$ commutators with $m^2$ image pairs each and $O(m^2)$ products of powers. Allowing $O(m^2)$ lines per trial covers all sums and exclusions in $O(m^7)$ lines. Build partitions once per node in $O(m^2)$ lines. Recover the pins and cache the ancestor sums in $O((\log m)^2)$ lines per node. Charging each node to a descendant leaf adds at most $O(m^2(\log m)^2)$ lines per leaf.

\paragraph*{From lines to bits.}
Overlapping rows and columns add at most $\tau$ reduced coefficients per variable in a covering bound. During addition and reduction all magnitudes are $O(M+p\tau+p)$, including the shifted constants. A guard adds at most $O((\log m)^2)$ copies of a variable. Word evaluations use Boolean pins and the two counting sums have thresholds at most $m$. Thus $O(m^4)$ bounds coefficients, thresholds and rule multipliers. A table line has at most $m^2$ variables, and each graph line uses at most a constant number of cell sums of size $m^2$. Variable indices among $O(m^4)$ variables need $O(\log m)$ bits. There are at most $p^{O((\log_p m)^2)}m^7$ lines, so absolute premise numbers cost $O((\log m)^2)$ bits. For $p^b$ leaves the total is $O(p^b m^9\log m)$ bits including shared lines.

\begin{proof}[Detailed proof of \Cref{lem:graph-to-mul}(a)]
Pin column $x$ to $y$ by a Boolean split. Cell $(1_G,x)$ must map to $(1_{Q'},y)$. Indeed, (G3) with the identity row excludes all other rows, and (G3) with the pin excludes all other columns. Adding the $m^2-1$ exclusions to the cell lower bound pins that cell. Normalization identifies its entry as $y$. Excluding all other entries by (G3) and using the entry lower bound gives
\[
 (X^{\mathrm{col}}_{x,y}\le0)\vee(X^{\mathrm{ent}}_{x,y}\ge1).
\]
Adding $X^{\mathrm{ent}}_{x,y}\ge0$ to the first disjunct and $-X^{\mathrm{col}}_{x,y}\ge-1$ to the second turns both into $X^{\mathrm{ent}}_{x,y}\ge X^{\mathrm{col}}_{x,y}$. Conversely, pinning the entry and the identity row forces that same cell and column. Using $(x,1_G)$ instead identifies rows with entries. These equalities cost $O(m^4)$ lines in total.

For each source cell $(x_1,x_2)$ and target row $y_1$, pin $x_1\mapsto y_1$ in the row indicators. Sum the (G3) exclusions of all target cells outside that row against the source cell's lower bound. Cache the resulting guarded lower bound of one on the $m$ cells $(y_1,b')$. This takes $O(m^2)$ additions for each of $m^3$ triples. For each target column $y_2$, the additional pin $x_2\mapsto y_2$ excludes the other $m-1$ cells in the cached sum. The selected cell forces its symbol by excluding the $m-1$ wrong symbols and using the entry lower bound. Substituting the indicator equalities above yields (M2) in $O(m)$ further lines per quadruple. Thus both stages take $O(m^5)$ lines. Each line has at most three literals and $O(m^2)$ signed variable indices, for $O(m^7\log m)$ bits overall.
\end{proof}

\begin{proof}[Detailed proof of \Cref{lem:graph-to-mul}(b)]
Write $x\mapsto y$ for $X_{x,y}\ge1$. Removing the other terms from an (M1) upper bound gives a pairwise conflict in any row or column. Two cuts with (M2) evaluate a product of pinned inputs. Adding the resulting pin to a pairwise conflict excludes any other image in that row or preimage in that column. Throughout, summing over choices uses the corresponding row or column lower bound as in \Cref{sec:encoding}.

\emph{Failed laws.} If $(ab)c\ne a(bc)$ in the target, pin preimages $x,y,z$ of $a,b,c$. Evaluating both bracketings gives these distinct images in the single row $(xy)z=x(yz)$. Sum out $z,y,x$ successively by column totality. Otherwise associativity identifies the left and right inverses supplied by the normalized Latin square, making the target a group.

For a group target, under $x\mapsto a$ try each $x^{-1}\mapsto b$. A value $b\ne a^{-1}$ sends $1_G$ to $ab\ne1_H$. Summing these exclusions against the inverse row gives the cached implication $x^{-1}\mapsto a^{-1}$. If $a^p\ne1_H$, pin a preimage $x$ and evaluate $x^j\mapsto a^j$ successively up to $j=p$. The final row is $1_G$. If $[[a,b],c]\ne1_H$, pin three preimages and evaluate the commutators using the cached inverse implications. Again $1_G$ acquires a second image. Summing out the preimages closes either case.

\emph{Derived subgroups.} For $w=[x,y]$ and $t\notin H'$, fix $x\mapsto a,y\mapsto b$. The forced image $[a,b]$ differs from $t$, giving $X_{w,t}\le0$ under the two pins. Sum out $a,b$. At a product $w=uv$, try both factor images. A choice outside $H'$ is already excluded, and two choices inside $H'$ have product different from $t$. This proves the same exclusion by induction on a word of commutators.

Conversely, for $t=[a,b]$ try preimages $x,y$. The forced match $[x,y]\mapsto t$ excludes every $w\notin G'$ by the upper bound on column $t$. For a product of two target factors, the induction hypothesis confines their preimages to $G'$ and (M2) places their product in the required column. Summing out both preimages gives the reverse exclusions. In either group the commutators span the derived subgroup and $[x,y]^j=[x^j,y]$ in class two, so words of length at most $\log_p m$ suffice. The two sets of exclusions reduce the row and column totals on $G'\times H'$ to $|G'|$ and $|H'|$ respectively. If these differ, subtract and round to a contradiction.

\end{proof}

\subsection{Removing the identity marks}

Let $\Gamma_0(L)$ retain the four vertex types and omit the three identity marks. Its axioms omit just the three identity equations in (G2).

\begin{proposition}\label{prop:unmarked}
For group targets the refutations of \Cref{thm:rescp,thm:unbounded-c} extend to $\Gamma_0$ with at most $m^2$ copies of the construction and constant additional width. Yet all Latin squares of order $m$ give $2$-$\WL$-indistinguishable graphs $\Gamma_0$. On the same graph axioms the Sherali--Adams relaxation obtained by multiplying each inequality by at most one literal is feasible.
\end{proposition}
\begin{proof}
Guess the images $a,b$ of the identity row and column. Their cell must map to $(a,b)$ by (G3) and the cell sum, so the identity entry maps to $ab$. In the target relabel rows, columns and entries by
\[
 r\mapsto a^{-1}r,\qquad t\mapsto tb^{-1},\qquad z\mapsto a^{-1}zb^{-1}.
\]
The corresponding permutation of cells preserves incidence since $(a^{-1}r)(tb^{-1})=a^{-1}(rt)b^{-1}$. These variable permutations give all marked axioms under the two pins. Replay the marked proof and discharge both pins by row sums. This uses $O(m^2)$ preparatory lines per branch and two extra side literals.

For refinement, represent a cell by its three coordinates, a row, column and entry. A point of one of the other types specifies just its own coordinate. Color an ordered pair by its two types and the coordinates in which both are defined and agree. These colors determine equality and adjacency. For a third vertex of fixed type, prescribe which of its coordinates must equal specified coordinates of either endpoint. Contradictory prescriptions are detected by the pair color. For a cell the numbers of choices with zero, one or two distinct coordinates fixed are $m^2,m,1$. If all three are fixed, two prescriptions come from one endpoint, forcing that cell. The pair color then decides the last equality. For a point there are $m$ or one choices. Inclusion--exclusion handles required inequalities. Thus every pair of colors to the third vertex has a count depending only on the original color and $m$. With one endpoint fixed the same argument gives the color multiplicities. This partition is stable under joint $2$-$\WL$ refinement.

For any list of at most three source vertices, choose a uniform target list with the same pair colors, including diagonal colors. The counts just proved give consistent marginals on deletion of any vertex. Indeed every target sublist has the same positive number of extensions, equal to the source count. The inverse lists give the same weights since the numbers of lists of each pattern coincide. Use these probabilities for products of matching indicators. They obey the row and column equations after multiplication by any indicator, by summing the corresponding conditional probabilities. For (G3) use the joint distribution on its two source vertices and the multiplying indicator's source vertex. Incompatible events are disjoint, so the inequality holds also after weighting by that indicator or its complement. Bounds and Boolean identities follow from the same marginals.
\end{proof}

\paragraph*{The effect of the marks.}
For the $c=2$ family in \Cref{thm:separation}, joint $2$-$\WL$ already distinguishes the marked graphs. Stable binary relations are closed under converse, intersection and composition, since refinement counts intermediate vertices. Through the cells incident with the marked column, rows can be identified with their entries, and similarly for columns using the marked row. Thus a pair of cells can be tested for exchanged row and column labels and equal entries. A cell $(x,y)$ has such a partner exactly when $xy=yx$. Counting these cells at each row recovers $|C_G(x)|$, whose distribution differs by Appendix~\ref{app:resolution}.

On the unmarked graphs, joint $3$-$\WL$ suffices for this family. Fix the first coordinate of a triple at any cell. Its three neighbors mark a row, column and entry. On the other coordinates, joint refinement simulates the preceding pair refinement by ignoring the first replacement color. The relabeling above makes these marks the identities, independently of the chosen cell. Thus the unmarked pair agrees at dimension two and differs at dimension three.

\section{Two-dimensional pencils of Type-A Suzuki groups}
\label{app:suzuki}

The groups $A_p(d,x\mapsto x^{p^s})$ give an explicit application of \Cref{thm:unbounded-c}(ii). Their trace slices form maximum alternating rank-metric codes~\cite[Eq.~(11) and Theorem~3.5]{LongobardiLunardonTrombettiZhou2019}. We compute the two-slice parameter directly.

\begin{proposition}[Trivial-centroid Type-A Suzuki / Frobenius family]\label{prop:frobenius}
Let $p$ be an odd prime, let $d \ge 5$ be odd, and identify $V = W = L \coloneqq \F_{p^d}$ as $\F_p$-vector spaces (so $c = d$). For $s \in \{1, 2\}$, define $\beta_s \colon L \times L \to L$ by $\beta_s(x, y) \coloneqq x y^{p^s} - x^{p^s} y$. Then:
\begin{enumerate}[(a)]
  \item $\mathcal{C}(\beta_s) = \F_p$ (trivial centroid) for both $s \in \{1, 2\}$.
  \item $G_{\beta_1} \not\cong G_{\beta_2}$ for all odd $d \ge 5$ (by contrast, for $d = 3$, $\beta_1(x,y)^{p^2} = -\beta_2(x,y)$ gives an isomorphism).
  \item For any generator $\alpha$ of $L/\F_p$, the two trace slices $B_1(x,y) = \tr_{L/\F_p}(\beta_s(x,y))$ and $B_2(x,y) = \tr_{L/\F_p}(\alpha \beta_s(x,y))$ have zero common radical, their 2D pencil $(B_1, B_2)$ is congruent over $\F_p$ to the single minimal-index Kronecker block $L_{(d-1)/2}$ (independent of $s \in \{1,2\}$), and their intertwining dimension is $\delta=\delta_S=d+1$.
\end{enumerate}
Consequently, \Cref{thm:unbounded-c}(ii) refutes $\Gamma(G_{\beta_1}) \cong \Gamma(G_{\beta_2})$ in bit-length $O(p^{3d+1}m^9\log m)$, hence $O(m^{11}\log m)$ (since $m = p^{2d}$).
\end{proposition}
\begin{proof}
Write $\sigma_s(x)=x^{p^s}$. Since $d$ is odd, $\gcd(s,d)=1$ for $s=1,2$. In particular, the values of $\beta_s$ span $L$. Indeed, if $\tr_{L/\F_p}(a\beta_s(x,y))=0$ for all $x,y$, trace duality gives $(ax)^{p^{d-s}}=a x^{p^s}$ for all $x$. The two Frobenius powers are distinct, so $a=0$.

\textbf{(a)} Let $(\phi, \psi) \in \mathcal{C}(\beta_s)$, so $\beta_s(\phi(x), y) = \beta_s(x, \phi(y))$ for all $x,y \in L$. Express $\phi(x) = \sum_{k=0}^{d-1} \theta_k x^{p^k}$ as a unique linearized polynomial over $L$. Expanding both sides as polynomials of degree $< p^d$ in $x$ and $y$ and comparing the coefficient of $x^{p^k} y^{p^s}$ yields $\theta_k = 0$ for all $k \notin \{0, s\}$, $\theta_s = -\theta_s$ (hence $\theta_s = 0$ as $p \neq 2$), and $\theta_0 = \theta_0^{p^s}$ (hence $\theta_0 \in \F_p$ as $\gcd(s,d) = 1$). Thus $\phi(x) = \theta_0 x$ and $\psi(z) = \theta_0 z$ with $\theta_0 \in \F_p$.

\textbf{(b)} Suppose $g, R \in \GL_{\F_p}(L)$ satisfy $\beta_2(g(x), g(y)) = R(\beta_1(x, y))$. Expand both maps as linearized polynomials
\[
  g(x) = \sum_{i \in \Z/d\Z} a_i x^{p^i},\qquad R(z) = \sum_{k \in \Z/d\Z} r_k z^{p^k}.
\]
Equate coefficients of $x^{p^u}y^{p^v}$ with indices modulo $d$. On the left the coefficient matrix is $M=\mathbf a\mathbf b^\top-\mathbf b\mathbf a^\top$ with $b_i=a_{i-2}^{p^2}$. On the right it is the skew matrix $N$ of a cycle with $N_{k,k+1}=r_k$. Since $R$ is invertible, $N=M$ has rank exactly two.

Two disjoint nonzero edges would give a principal Pfaffian $\pm r_k r_\ell\ne0$ on their endpoints, since a cycle of length $d\ge5$ has no four-cycle. Thus all nonzero edges lie on three consecutive vertices $J_0=\{k,k+1,k+2\}$. The column space of $M$ is $\mathrm{span}_L(\mathbf a,\mathbf b)$, so $\supp(\mathbf a)\subseteq J_0\cap(J_0-2)=\{k\}$. This gives $M_{k,k+2}=a_k^{p^2+1}\ne0=N_{k,k+2}$, a contradiction.

\textbf{(c)} Over $\overline{\F}_p$, split $L\otimes_{\F_p}\overline{\F}_p$ into its $d$ embeddings in $\sigma_s$-cycle order. Frobenius $\sigma_s$ shifts coordinates and multiplication by $\alpha$ is diagonal with distinct entries $\alpha_j$. In these coordinates the trace pairing is the dot product. For $[a:b]\in\mathbb P^1(\overline{\F}_p)$ the pencil $aB_1+bB_2$ has matrix
\[
 (M y)_j=w_jy_{j+1}-w_{j-1}y_{j-1},\qquad w_j=a+b\alpha_j .
\]
At most one edge of this cycle has zero weight, including at infinity. Delete an endpoint of that edge, or any vertex if all weights are nonzero. The remaining even path has a unique perfect matching of nonzero weight, so its principal Pfaffian is nonzero. Odd dimension now forces rank $d-1$ at every projective point (cf.~\cite{GowQuinlan2009}).

In the Kronecker form over $\F_p$, a nonempty regular summand has a nonzero homogeneous determinant of positive degree. It has a projective root over $\overline{\F}_p$. There the summand loses rank and no other block can exceed its generic rank, contradicting the constant rank above. Thus there is no regular summand. Generic corank one leaves exactly one singular block $L_k$ with $k=(d-1)/2$. In a common basis we obtain
\[
  B_1 \sim \begin{pmatrix} 0 & E_1 \\ -E_1^\top & 0 \end{pmatrix}, \qquad
  B_2 \sim \begin{pmatrix} 0 & E_2 \\ -E_2^\top & 0 \end{pmatrix},
\]
where $E_1 = [I_k \; 0]$ and $E_2 = [0 \; I_k] \in M_{k \times (k+1)}(\F_p)$. Here $\ker B_1 \cap \ker B_2 = \{0\}$. Writing $S = \begin{pmatrix} S_{11} & S_{12} \\ S_{21} & S_{22} \end{pmatrix}$ and $T = \begin{pmatrix} T_{11} & T_{12} \\ T_{21} & T_{22} \end{pmatrix}$, the intertwining equations $T B_i = B_i S$ ($i = 1, 2$) decouple into:
\begin{itemize}
  \item $T_{11} E_i = E_i S_{22}$ ($i=1,2$) $\implies T_{11} = \lambda I_k,\ S_{22} = \lambda I_{k+1}$ ($\lambda \in \F_p$, dimension $1$);
  \item $E_i T_{22}^\top = S_{11}^\top E_i$ ($i=1,2$) $\implies S_{11} = \mu I_k,\ T_{22} = \mu I_{k+1}$ ($\mu \in \F_p$, dimension $1$);
  \item $T_{21} E_i = -E_i^\top S_{12}$ ($i=1,2$) $\implies S_{12} = 0,\ T_{21} = 0$. Indeed, writing $A=S_{12}$ and $D=T_{21}$, compare $[D\;0]=-[A;0]$ and $[0\;D]=-[0;A]$, where semicolons denote vertical stacking. The last column of $A$ vanishes by the first identity and its first column by the second. Comparing the first row gives $A_{1,j}=0$ for $j\le k$. On the overlap $A_{i,j}=A_{i-1,j+1}$ for $2\le i\le k$, $1\le j\le k$. Thus all entries vanish, and so does $D$.
  \item $E_i S_{21} = -T_{12} E_i^\top$ ($i=1,2$) $\implies (S_{21})_{a+1,b} = (S_{21})_{a,b+1}$ for all $1 \le a \le k, 1 \le b \le k-1$, so $S_{21}$ is an arbitrary $(k+1)\times k$ Hankel matrix (uniquely determining $T_{12}$), of dimension $2k = d - 1$.
\end{itemize}
The common radical is zero, so $\delta_S=\delta = 1 + 1 + (d - 1) = d + 1$.
\end{proof}

\subsection{Congruence of all two-dimensional pencils}

\begin{corollary}[Identical pencil types in nonisomorphic groups]\label{cor:all-2d-sep}
For prime $d\ge5$ and odd prime $p$, every two-dimensional pencil in either group of \Cref{prop:frobenius} is congruent over $\F_p$ to $L_{(d-1)/2}$. Thus the individual pencil types agree everywhere, yet the groups have original-variable $\ResCP$ refutations of bit-length $O(m^{11}\log m)$ for $m=p^{2d}$. Enumerating $\GL_d(\F_p)$ takes $m^{\Theta(d)}$ cases.
\end{corollary}
\begin{proof}
By trace duality a basis of the pencil has functionals $\tr_{L/\F_p}(a\,\cdot)$ and $\tr_{L/\F_p}(b\,\cdot)$ with $b/a\notin\F_p$. Since $d$ is prime, $b/a$ generates $L$. The cycle weights for projective parameters $[u:v]$ are $a_j(u+v(b/a)_j)$, where subscripts denote conjugates. At most one vanishes anywhere over $\overline{\F}_p$. The path Pfaffian and Kronecker argument of \Cref{prop:frobenius}(c) applies unchanged.
\end{proof}

\begin{example}[A fixed-dimensional comparison]\label{ex:ms-genus3}
For $p\ge5$, the points $(0,0)$ and $(2,2)$ on $y^2=x^3-2x$ have different $2$-torsion status. The associated groups~\cite[Section~1.3]{MaglioneStanojkovski2025} share a Pfaffian cubic but are nonisomorphic. Here $d=6$ is fixed, whereas \Cref{cor:all-2d-sep} gives identical pencils in growing dimension.
\end{example}

\section{Limitations of the point test}
\label{sec:negatives}

For coherent color matrices over the rationals, feasibility of the point equations is determined entirely by the pairwise colors of the pinned vertices. In particular, pinning a single vertex can leave every target vertex feasible even for nonisomorphic graphs.

\begin{theorem}[Coherent-algebra $2$-$\WL$ collapse and spectral boundary]\label{thm:negatives}
Let $G, H$ be $2$-$\WL$-indistinguishable graphs with coherent color matrices $A_1,\dots,A_r$ and $B_1,\dots,B_r$ sharing the same structure constants and transpose involution.
\begin{enumerate}[(i)]
  \item Over $\Q$ (and $\R$), for any $t \ge 1$ pinned vertex pairs $(u_1,\dots,u_t) \mapsto (v_1,\dots,v_t)$, the bidirectional coherent-algebra intertwiner system $S A_k = B_k S$ ($1 \le k \le r$), $S e_{u_j} = e_{v_j}$, $S^\top e_{v_j} = e_{u_j}$ is feasible if and only if the $t$-tuple of pairwise coherent colors agrees: $e_{u_j}^\top A_k e_{u_\ell} = e_{v_j}^\top B_k e_{v_\ell}$ for all $k, j, \ell$.
  \item For the nonisomorphic strongly regular graphs $\mathrm{Shrikhande}$ and $\mathrm{Rook}(4\times 4)$ (parameters $(16,6,2,2)$), the single-vertex bidirectional coherent-algebra graph is complete ($K_{16,16}$) over $\Q$ and over every prime field $\F_p$ (including $\F_2$ and $\F_3$).
  \item Let $G,H$ be cospectral walk-regular graphs and write $E_\lambda$ for their spectral projections. The real system $S E_\lambda(G) = E_\lambda(H) S$, $S e_u = e_v$, $S^\top e_v = e_u$ is feasible for every pair $(u,v) \in V(G) \times V(H)$, yielding $K_{n,n}$.
\end{enumerate}
\end{theorem}

\subsection{Coherent algebras and spectral projections}

\begin{proof}[Proof of \Cref{thm:negatives}]
\textbf{(i) Over $\Q$ (and $\R$) via module Gram matrices.}
Let $\mathcal{A}(G) = \mathrm{span}_\Q\{A_1,\dots,A_r\}$ and $\mathcal{A}(H) = \mathrm{span}_\Q\{B_1,\dots,B_r\}$ be coherent algebras with identical multiplication structure constants $A_i A_k = \sum_\ell p_{ik}^\ell A_\ell$, $B_i B_k = \sum_\ell p_{ik}^\ell B_\ell$, and identical transpose involution $A_i^\top = A_{i^*}$, $B_i^\top = B_{i^*}$.

Suppose first that $S \in M_n(\Q)$ satisfies $S A_k = B_k S$, $S e_{u_j} = e_{v_j}$, and $S^\top e_{v_j} = e_{u_j}$ for all $k, j$. Then for all $k, j, \ell$,
\[
  e_{v_j}^\top B_k e_{v_\ell}
  = e_{v_j}^\top B_k S e_{u_\ell}
  = e_{v_j}^\top S A_k e_{u_\ell}
  = (S^\top e_{v_j})^\top A_k e_{u_\ell}
  = e_{u_j}^\top A_k e_{u_\ell}.
\]
Conversely, assume $e_{u_j}^\top A_k e_{u_\ell} = e_{v_j}^\top B_k e_{v_\ell}$ for all $k, j, \ell$. Define the $\mathcal{A}$-invariant subspaces
\[
\begin{aligned}
  U &\coloneqq \mathrm{span}_\Q\{A_i e_{u_j} : 1 \le i \le r,\ 1 \le j \le t\} \le \Q^n,\\
  U' &\coloneqq \mathrm{span}_\Q\{B_i e_{v_j} : 1 \le i \le r,\ 1 \le j \le t\} \le \Q^n.
\end{aligned}
\]
The Gram matrices of the generating families coincide identically:
\[
\begin{aligned}
  \langle A_i e_{u_j}, A_k e_{u_\ell} \rangle
  &= e_{u_j}^\top A_i^\top A_k e_{u_\ell}
  = \sum_{s=1}^r p_{i^* k}^s \bigl(e_{u_j}^\top A_s e_{u_\ell}\bigr)\\
  &= \sum_{s=1}^r p_{i^* k}^s \bigl(e_{v_j}^\top B_s e_{v_\ell}\bigr)
  = \langle B_i e_{v_j}, B_k e_{v_\ell} \rangle.
\end{aligned}
\]
By positive definiteness the two families have the same linear relations. Thus $A_i e_{u_j}\mapsto B_i e_{v_j}$ defines an isometry $S_0:U\to U'$ sending $e_{u_j}$ to $e_{v_j}$, since $I$ is a sum of diagonal basis matrices. Extend by zero on $U^\perp$. Equal structure constants give $SA_k=B_kS$ on $U$, and transpose closure makes $U^\perp$ invariant, so both sides vanish there. Finally $S^\top S$ is the orthogonal projection onto $U$, giving $S^\top e_{v_j}=e_{u_j}$. Over finite fields isotropic subspaces can obstruct this Gram argument.

\textbf{(ii) Shrikhande vs.\ $\mathrm{Rook}(4\times 4)$ over $\Q$ and every $\F_p$.}
Both graphs are vertex-transitive strongly regular graphs with parameters $(16, 6, 2, 2)$, so their rank-$3$ coherent algebras are spanned by $\{I, A, J\}$ and $\{I, B, J\}$, satisfying $A^2 = 4I + 2J$ and $B^2 = 4I + 2J$. By vertex-transitivity, feasibility for one pair $(u,v)$ implies feasibility for every pair $(u,v)$, yielding $K_{16,16}$.

For $\Q$ and every prime $p \ge 5$, fix $(u,v)$ and set $v_0 = e_u$, $v_1 = A e_u$, $v_2 = (J - I - A) e_u$, and $w_0 = e_v$, $w_1 = B e_v$, $w_2 = (J - I - B) e_v$. Using $A^2 = 4I + 2J$ and $AJ = 6J$, one checks directly that
\[
  A v_0 = v_1, \qquad A v_1 = 6 v_0 + 2 v_1 + 2 v_2, \qquad A v_2 = 3 v_1 + 4 v_2,
\]
and identically for $B$ on $(w_0, w_1, w_2)$. Therefore the rank-$3$ matrix
\[
  S_{u,v} \coloneqq w_0 v_0^\top + \frac{1}{6} w_1 v_1^\top + \frac{1}{9} w_2 v_2^\top
\]
satisfies $S_{u,v} A = B S_{u,v}$, $S_{u,v} J = J S_{u,v}$, $S_{u,v} e_u = e_v$, and $S_{u,v}^\top e_v = e_u$. Since $6$ and $9$ are invertible modulo every prime $p \ge 5$, reducing $S_{u,v}$ modulo $p$ establishes feasibility for all $p \ge 5$.

In characteristics two and three the factor $1/6$ is undefined. By vertex transitivity we may fix $u=v=0$. The equations $SA=BS$, $SJ=JS$, $Se_0=e_0$ and $S^\top e_0=e_0$ give a system of $544$ equations in $256$ unknowns. Exact elimination gives coefficient and augmented ranks $(159,159)$ over $\F_2$ and $(167,167)$ over $\F_3$, so both systems are consistent. The calculation is included in \path{scripts/verify_claims.py}.

\textbf{(iii) Cospectral walk-regular graphs.}
In a walk-regular graph, each spectral projection $E_\lambda(G)$ has constant diagonal $d_\lambda = \rank(E_\lambda)/n$. Define
\[
 S_{u,v} \coloneqq \sum_{\lambda : d_\lambda > 0} d_\lambda^{-1} E_\lambda(H) e_v e_u^\top E_\lambda(G).
\]
Then $S_{u,v} E_\mu(G) = E_\mu(H) S_{u,v}$, $S_{u,v} e_u = \sum_\lambda E_\lambda(H) e_v = e_v$, and $S_{u,v}^\top e_v = e_u$.
\end{proof}

\subsection{Block supports and commutator actions}\label{app:three-actions}

Let $W=\F_p^c$. Choose a primitive cube root $\zeta\in\F_p$ and put $\mathcal Z=\{1,\zeta,\zeta^2\}$. In $W$ label five lines by
\[
 w_a=e_1+a e_2\quad(a\in \mathcal Z\cup\{0\}),\qquad w_\infty=e_2 .
\]
For $3\le j\le c$ add a fresh label $a_j$ with $w_{a_j}=e_j$. Write $I$ for the set of labels. Let $\pi$ transpose $1,\zeta$ and fix the other labels. Give the blocks $U_i$ for $1,\zeta,\zeta^2,0,\infty$ dimensions $2,4,6,8,10$, respectively, and give each extra block dimension two. Choose a nondegenerate alternating form $b_i$ on each block. On $V=\bigoplus_{i\in I} U_i$ put
\[
 \beta(x,y)=\sum_i b_i(x_i,y_i)w_i,\qquad
 \gamma(x,y)=\sum_i b_i(x_i,y_i)w_{\pi(i)} .
\]
Both maps have zero radical and their values span $W$. Let $B,C$ be their coordinate tuples.

\begin{proof}[Proof of \Cref{prop:varying}]
For each line $\ell\le W$ consider $U_\beta(\ell)=\{x:\beta(x,V)\subseteq\ell\}$. Testing one block at a time shows that $U_\beta(\langle w_i\rangle)=U_i$ and all other lines give zero. The same holds for $\gamma$ with labels permuted by $\pi$. A pseudo-isometry would carry $U_\beta(\ell)$ onto $U_\gamma(R\ell)$. Dimensions eight and ten force $R$ to preserve the two coordinate lines of the first plane. On that plane it therefore acts on slopes by $a\mapsto h a$. Dimension six fixes $\zeta^2$, forcing $h=1$, whereas dimension four sends $\zeta$ to $1$.

Now fix any $u\in V$ and put $J=\{i:u_i\ne0\}$. Choose $h\in \mathcal Z$ with $h(J\cap \mathcal Z)=\pi(J\cap \mathcal Z)$. This is possible because the cyclic group acts transitively on subsets of each size. Thus $R=\diag(1,h,1,\ldots,1)$ sends the active source lines onto the active target lines. For a permutation $\sigma$ of $J$ and nonzero scalars $s_i$ we have $Rw_i=s_i w_{\pi(\sigma(i))}$.

For $i\in J$ choose $v_i\in U_i$ with $b_i(u_i,v_i)=1$. On the sum of the resulting symplectic planes define
\[
 Su_i=u_{\sigma(i)},\qquad Sv_i=s_i v_{\sigma(i)} .
\]
Let $P$ be the inverse on this sum of planes. Extend $S,P$ by zero on the sum of the blockwise orthogonal complements, including all inactive blocks. On each active plane $\gamma(Su_i,Sv_i)=s_iw_{\pi(\sigma(i))}=Rw_i$. Different planes pair to zero, so $\gamma(Sx,y)=R\beta(x,Py)$ for all $x,y$. Hence $S^\top C_i=(RB)_iP$, or $T(RB)_i=C_iS$ with $T=P^\top$ by skew-symmetry. Both $S$ and $P$ fix $u$, so $(u,u)$ is an edge. All three choices of $R$ fix the hyperplane $x_2=0$ pointwise.
\end{proof}

\begin{remark}[Support and multiplicity]
In the five-block pencil above a vector meeting every block sees the full set of five lines. The three rotations preserve that set. Their failure to match multiplicities appears only when one asks the same rotation to work across the whole matching.
\end{remark}

\subsection{Obstructions to slice selection and field propagation}

Two examples show why the hypotheses in \Cref{thm:unbounded-c} cannot be dropped without replacement:
\begin{enumerate}
  \item \emph{Slice-span dimension alone does not yield $O(\log d)$ slice extraction:} Consider the $(d-1)$-dimensional alternating space $\mathcal{B} = \mathrm{span}\{e_1 e_i^\top - e_i e_1^\top : 2 \le i \le d\} \le \mathrm{Alt}_d(\F_p)$, which satisfies $\bigcap_{B \in \mathcal{B}} \ker B = \{0\}$ yet every nonzero matrix in $\mathcal{B}$ has rank $2$. For any $r$ slices $A_1,\dots,A_r \in \mathcal{B}$, $\dim(\bigcap_{j=1}^r \ker A_j) \ge d - 1 - r$, so reaching zero common radical requires $r \ge d - 1$, and taking $T = 0$ with $\im(S) \subseteq \bigcap_{j=1}^r \ker A_j$ gives $\delta_S \ge d(d - 1 - r) = \Omega(d^2)$ for $r = O(\log d)$. Thus slice-extraction approaches to \Cref{thm:unbounded-c}(ii) require additional rank or nondegeneracy structure beyond high slice-span dimension.
  \item \emph{Local-algebra centroids require embedding dimension:} For a commutative local $\F_p$-algebra $A = \F_p[x_1,\dots,x_t]/(x_1,\dots,x_t)^2$, the maximal ideal $\mathfrak{m}$ has nilpotency index $a = 2$ ($\mathfrak{m}^2 = 0$), yet requires $t$ generators. The alternating map $\beta \colon A^2 \times A^2 \to A$, $\beta((x,y),(x',y')) = xy' - yx'$, has centroid $\mathcal{C}(\beta) \cong A$ and local rank one, while $t = \dim_{A/\mathfrak{m}}(\mathfrak{m}/\mathfrak{m}^2)$ can be arbitrarily large. Extending \Cref{thm:unbounded-c}(i) to non-field local centroids therefore requires controlling the embedding dimension (or avoiding generator-by-generator pinning).
\end{enumerate}

\section{Formalization in Lean 4}
\label{sec:lean}

In the Lean statement of \Cref{thm:hall-equiv}, the matching condition is
\[
  \exists\,\varphi:\F^d\xrightarrow{\sim}\F^d\quad
  \forall u\ \exists S,T\quad
  (\forall i,\ TB_i=C_iS)\ \land\ Su=\varphi(u)\ \land\ T^\top\varphi(u)=u .
\]
Here $\varphi$ is a bijection of sets. The witnesses may change with $u$, whereas the conclusion supplies one $g\in\GL_d(\F)$ with $g^\top C_i g=B_i$ for every $i$. The proof extracts layer dimensions and fibre counts from $\varphi$ and uses these data to construct $g$ (\Cref{tab:lean-map}).

\begin{center}
\small
\begin{tabularx}{\linewidth}{@{}p{.32\linewidth}X@{}}
\toprule
Result & Verification \\
\midrule
\Cref{thm:hall-equiv} & Lean, including all three conditions, the component structure and the deficient component.\\
\Cref{cor:compact-hall} & Paper proof of the single-fibre criterion.\\
\Cref{prop:varying} & Lean in bilinear coordinates, for all stated field sizes and ranks.\\
\Cref{lem:graph-to-mul,lem:linearity-sim} & Paper proofs of incidence, subgroup preservation and coordinate extraction.\\
\Cref{thm:separation} & Paper proofs for both families, including the direct CNF encoding.\\
\Cref{lem:modp-sim,lem:guard-tree} & Lean checks the core inferences described below. The quantitative bounds and tree induction are paper proofs.\\
\Cref{thm:rescp,thm:unbounded-c,cor:avg-case} & Paper proofs, including the width and bit bounds. Appendix~\ref{app:checks} checks individual refutations from (M1)--(M2) for $c=1,2$.\\
\bottomrule
\end{tabularx}
\end{center}

\paragraph*{Quadratic forms and components.}
The formal proof of \Cref{prop:semisimple-swap} constructs and normalizes the adjoint pairing in \texttt{MatrixStarAdjoint} and \texttt{FixedFormNormalization}. In the symmetric case the paper reads the discriminant from a single fibre. The induction in \texttt{QuadraticFibres} uses the full distribution from \Cref{lem:layer-fibres}. It splits off a line with the same nonzero value on each side and cancels its contribution to the counts. The orthogonal complements then have equal fibre counts in one lower dimension.

For part~(iii) of \Cref{thm:hall-equiv}, \texttt{hall\_characterization} takes the quotient of the disjoint union of the two sides by the equivalence relation generated by the edges. Reversing and composing witnesses makes each component containing an edge complete bipartite. Bijections between its two sides assemble into a matching when all components balance. Otherwise equality of the total sizes forces a component with more left than right vertices.

The formulation of \Cref{prop:varying} in \texttt{Blocks.three\_actions} uses the bilinear identity $\gamma(Sx,y)=R\beta(x,Py)$, where $P=T^\top$. The three possible actions suffice pointwise although no single action gives a pseudo-isometry.

\paragraph*{Proof systems.}
The calculus in \path{ResCP.lean} represents a clause by a finite set of integer linear inequalities. Its soundness theorem applies to integer assignments. The derivation \texttt{ResCP.replay} starts with Boolean bounds, gap clauses and an integer lift of a certificate from \Cref{lem:modp-sim}(c). It uses repeated addition and a final reduction modulo $p$, whereas the size estimate in Appendix~\ref{app:rescp-details} uses binary doubling and intermediate reductions. The formal derivation has width at most five. The same bound covers the final count from row, column and exclusion premises (\texttt{ResCP.hallCount}) and the local guard inferences (\texttt{recover}, \texttt{inheritLine}, \texttt{returnNode}).

For the single-factor variant in Appendix~\ref{app:resolution}, \texttt{PartialIsometries} gives the extension lemma and \texttt{treeLower} and \texttt{hyperLower} give the abstract counting bounds. The passage to graph clauses and the two families of \Cref{thm:separation} are treated in Appendix~\ref{app:resolution}.

The development uses Lean~4 and Mathlib4 v4.36.0~\cite{Mathlib436}. The audited declarations depend only on \texttt{propext}, \texttt{Classical.choice} and \texttt{Quot.sound}.

\begin{table}[t]
\centering
\small
\caption{From a matching to a simultaneous congruence in Lean.}
\label{tab:lean-map}
\begin{tabularx}{\linewidth}{@{}p{2.3cm}p{5cm}X@{}}
\toprule
Result & Lean theorem & Conclusion \\
\midrule
\Cref{lem:layer-dim} & \texttt{matching\_\allowbreak{}imp\_\allowbreak{}layer\_\allowbreak{}dim\_\allowbreak{}eq} & $\dim(e_B U) = \dim(e_C U)$ \\
\Cref{lem:layer-fibres} & \texttt{matching\_\allowbreak{}imp\_\allowbreak{}layer\_\allowbreak{}fibres\_\allowbreak{}eq} & Equal quadratic value fibres on layers \\
\Cref{lem:visible-star} & \texttt{visible\_\allowbreak{}or\_\allowbreak{}star\_\allowbreak{}partner} & The projection to a block or its partner kills $\ker\rho$ \\
\Cref{prop:semisimple-swap} & \texttt{semisimple\_\allowbreak{}swap\_\allowbreak{}bridge\_\allowbreak{}of\_\allowbreak{}matching\_\allowbreak{}data} & Swap isometry in $E/\rad(E)$ in all three cases \\
\Cref{lem:hensel} & \texttt{involution\_\allowbreak{}hensel\_\allowbreak{}lift}, \texttt{exists\_\allowbreak{}hensel\_\allowbreak{}lift\_\allowbreak{}mod\_\allowbreak{}ideal} & Lift $z = y(y^*y)^{(p^a-1)/2}$ in odd characteristic \\
\Cref{lem:swap-isom} & \texttt{mod\_\allowbreak{}nil\_\allowbreak{}isometry\_\allowbreak{}imp\_\allowbreak{}simCongruent} & $g^\top C_i g = B_i$ after lifting the swap \\
\Cref{thm:hall-equiv} & \texttt{perfectMatching\_\allowbreak{}iff\_\allowbreak{}simCongruent} & (i)$\Leftrightarrow$(ii) over odd finite fields \\
\bottomrule
\end{tabularx}
\end{table}

\section{Two examples of table refutations}\label{app:checks}

The same shortage of columns can arise in different ways. At order $243$, four central elements must map into a center of order three. For four noncentral rows, modular elimination identifies a single coset of order three that must contain all four images. At order $729$ the centers have equal size. In that example the choice of a linear functional depends on the action on the center.

The four derivations below start at the table axioms (M1)--(M2). For each derivation, \path{scripts/verify_claims.py} reconstructs every line from these axioms or earlier lines and checks that the last clause is empty. The passage from graph to table axioms is proved in Appendix~\ref{app:rescp-details}.

\subsection{Eliminating a shared column coordinate}

Consider the groups on $\F_3^4\times\F_3$ with product
\[
 (u,z)(v,t)=(u+v,z+t+u_1v_2+\epsilon u_3v_4).
\]
Write $G$ for the group with $\epsilon=0$ and $H$ for the one with $\epsilon=1$. Both derived subgroups have order three. The centers have orders $27$ and $3$, respectively.

The first proof uses the four central rows $(\pm e_3,0),(\pm e_4,0)$ of $G$. Each commutes with every preimage of a target test element. If a proposed image fails to commute with that element, (M2) gives two images of the same source product. Summing over the preimages rules out the proposal. In each target symplectic plane, testing against the second basis vector and its difference from the first gives $a\equiv a+b\equiv0\pmod3$ for the two coordinate forms. The first constraint gives $a=0$. In the second, the surviving weights are zero and three, so $a+b=3Y$ for the sum $Y$ of the indicators of weight three. Since $b\le2$, splitting on $Y$ forces $b=0$. Only the three central columns remain for the four rows.

\paragraph*{Four noncentral rows.}
For the second proof put $z=(0,1)$, $e=(e_1,0)$ and $f=(e_2,0)$. Evaluating $z=(ef)(fe)^2$ for all images of $e,f$ puts the image of $z$ in $H'$. The identity column excludes $1_H$, leaving $z\mapsto (z')^r$ for a generator $z'$ of $H'$ and $r=1,2$. Fix $r$. The four rows
\[
 x\in\{e,\ (e_1+e_3,0),\ (e_1+e_4,0),\ ez\}
\]
have the same commutator $[y,x]=z^{-y_2}$ for every $y$. This is why the same column form occurs in all four equations below.

Choose $t_j$ lifting $-e'_2,e'_1,-e'_4,e'_3$, respectively, so that $[t_j,h]=(z')^{h_j}$. With $[b]_3$ the representative in $\{0,1,2\}$, set
\[
 A_{xj}=\sum_h h_jX_{x,h},\qquad D_j=\sum_y [r y_2]_3 X_{y,t_j}.
\]
Under $x\mapsto h$ and $y\mapsto t_j$, the product identity $yx=xy z^{-y_2}$ forces $h_j+r y_2\equiv0\pmod3$. For exponent $-1$ the equivalent identity $xy=yxz$ uses only positive powers. A mismatch gives two images of one product by (M2). Summing the exclusions in the column of $t_j$ gives $D_j=[-h_j]_3$ under the first pin. Adding $A_{xj}=h_j$ and discharging the pin gives, for $L=A_{xj}+D_j$,
\[
  0\le L\le3,\qquad (L\le0)\vee(L\ge3).
\]
For $x\ne e$, the combination
\[
 (A_{ej}+D_j)+2(A_{xj}+D_j)\equiv A_{ej}-A_{xj}\pmod3
\]
eliminates $D_j$ by \Cref{lem:modp-sim}(c). The column of $t_j$ intersects both rows. Grouping the indicators of each form by residue and expanding the sums in every inference, including splits, retains these shared variables. The reduced form is $A_{ej}+\sum_h[-h_j]_3 X_{x,h}$. Distinct coordinate values would give $1,2$ or $4$, each ruled out by the gaps at $0$ and $3$.

There are $2\cdot3\cdot4=24$ eliminations, one for each choice of $r$, row $x\ne e$ and coordinate $j$. Once $e\mapsto h_0$ is fixed, all four rows must use the three columns in $h_0H'$. The contradiction $4\le3$ holds for every $h_0$ and both choices of $r$. The two proofs have maximum widths three and five, respectively.

\subsection{A Hall count with a center of rank two}

Let $G=\mathrm{UT}_3(\F_3)^2$ and $H=\mathrm{UT}_3(\F_9)$. In both groups the center equals the derived subgroup and has order nine. The two proofs exploit different consequences of the determinant pairing on $\F_9^2$.

First, the centralizer of every noncentral $h\in H$ is abelian, since its quotient vectors lie on one $\F_9$-line. In $G$, a noncentral $x$ in the first factor commutes with a noncommuting pair $y,z$ in the second. Under $x\mapsto h$, a central $h$ is excluded by considering the images of any element that fails to commute with $x$. For noncentral $h$ the images of $y,z$ must both lie in $C_H(h)$, where they commute. In either direction a mismatch follows from (M2) for the two product orders and a row or column conflict. Summing out the images of $z,y,x$ in turn gives a refutation of width three.

\paragraph*{The Hall count.}
For the second proof write the center additively and let $z_1,z_2$ be the basic commutators of the source planes. The images of $w=z_1+z_2$ and $z_2$ determine the action $R$. Commutativity excludes noncentral images as above. Of the $9^2$ remaining pairs, $33$ send a nonzero word to zero. Each of the other $48$ pairs determines a nonzero $r=Rz_1=Rw-Rz_2$.

Let $x$ lift $e_1$ in the first plane. The functional $\mu(d)=\det(r,d)$ kills every commutator of $x$ after applying $R$. The projected intertwining equation is therefore $C_\mu S e_1=0$. Every nonzero target slice is nonsingular, since the determinant pairing over $\F_9$ against a nonzero vector takes all field values. Thus $Se_1=0$. The same reasoning applies to each basis vector, with a functional killing $Rz_2$ on the second plane. Hence $S=0$, and the source slice images span the quotient, forcing $T=0$. Only the edge $(0,0)$ remains, so $A=\{0,e_1\}$ has $N(A)=\{0\}$.

To see how the projection enters the table proof, suppose $x\mapsto h$ with $v=hH'\ne0$. Some basis vector $t$ satisfies $\mu(\gamma(t,v))\ne0$. For every preimage $y$ of its lift $\hat t$, the commutator $[x,y]$ is $0$ or $\pm z_1$. Since $d=[h,\hat t]\ne0$, evaluating $(xy)(yx)^2$ in the appropriate order excludes zero and forces the image of $z_1$ to be $d$ or $-d$. Summing over $y$ gives a disjunction shared by all actions. Both alternatives contradict $z_1\mapsto r$ when $\mu(d)\ne0$. Weighting the exclusions gives
\[
 \sum_h [\mu(\gamma(t,hH'))]_3 X_{x,h}\le0 .
\]
Nonnegativity and division give the exclusion for each positive coefficient. One projected equation suffices for each failed pair here, whereas the noncentral rows at order $243$ require two equations.

The guard for each invertible pair recovers both pins and hence all nine central images. Multiplication by central elements propagates the exclusions to $xG'$. The nine rows of $G'$ and the nine of $xG'$ must use the nine columns of $H'$. Thus every invertible branch gives $18\le9$. Discharging the two basis rows closes the proof at width four.

\paragraph*{Certificates at the scalar level.}
For comparison, take $B=(J_{12},J_{34})$ and $C=(J_{12}+J_{34},J_{13})$ on $\F_3^4$. For each of the $48$ actions, enumeration of the solutions of $T(RB)_i=C_iS$ gives a point graph with an isolated left vertex. Elimination for each of its $81$ possible images yields $3{,}888$ certificates in total, checked by summing the original equations with the indicated multipliers. For one certificate involving a slice equation and a nonzero target vector, a width-four derivation starts from the gap clauses for one-hot encodings of the scalars.


\section{Counting and restricted resolution}\label{app:resolution}

Both lower bounds in \Cref{thm:separation} rest on the same property of small partial isometries. A prescribed new vector has many possible images, even after its pairings with the old domain have been fixed. This freedom persists in both families although the two upper bounds count different sets of elements.

\paragraph*{The orthogonal family.}
Take $k=12n$ with $n\ge2$. Write the groups on $U^3\times\F_p^3$ with multiplication
\[
 (x,a)(y,b)=(x+y,a+b+\tfrac12\beta(x,y))
\]
and similarly for $\gamma$, the maps given by $B,C$ in \Cref{prop:orthogonal-deficit}. Both groups have order $m=p^{6k+3}$ and center equal to the derived subgroup. For every $x$ the spans of the three vectors $B_i x$ and of the three $C_i x$ have the same dimension, since $C_i x=(I_3\otimes P_-P_+^{-1})B_i x$. Thus corresponding elements have equal centralizer orders. Even testing the two point equations with separate witnesses leaves a perfect matching at $R=I$. With a common witness, the set $A_+$ of nonzero isotropic pure tensors has neighbors only in $A_-$ for every $R$, and
\[
 |A_+|-|A_-|=2(p^2+p+1)(p-1)p^{k-1}.
\]
Using this $A_+$ in Steps~2--3 of \Cref{thm:rescp} gives the upper bound after the conversion below. For each proposed image outside $A_-$, elimination uses the full system with the same $S,T$ in both point equations.

The count also has a description in the group language. Write $\mathcal D(x)=\{[x,g]:g\in G\}$ and identify the center with $\bigwedge^2 V_0$. If $x$ has quotient vector $\sum_i b_i\otimes u_i$ in a basis $(u_i)$ of $U$, then $\mathcal D(x)=\sum_i b_i\wedge V_0$ by nondegeneracy of the pairing on $U$. Since $\dim V_0=3$, this space has dimension two precisely for a nonzero pure tensor, and then determines its first factor up to scale. Thus $x$ lies over $A_+$ exactly when there is a $y$ with
\[
 |\mathcal D(x)|=|\mathcal D(y)|=|\mathcal D(xy)|=p^2,\qquad \mathcal D(x)\ne \mathcal D(y),\qquad xy=yx .
\]
Indeed, two pure tensors with independent first factors have a pure sum only if their second factors are proportional. Commutation then says that the common second factor is isotropic. Conversely, for an isotropic tensor one may keep the second factor and choose any independent first factor. The same test defines the lifts of $A_-$ in the other group. For fixed $p$ it uses a bounded number of variables even on the marked graphs, since the identity marks identify rows and columns with entries and a cell records a product. Counting the elements satisfying the test gives $p^3|A_\pm|$, one full central coset for each quotient vector.

\paragraph*{The symplectic product family.}

Fix $n\ge2$. Write $H_r$ for $\F_p^{2r}\times\F_p$ with product
\[
 (v,a)(w,b)=(v+w,a+b+\tfrac12\omega(v,w)),
\]
where $\omega$ is a nondegenerate alternating form. Bilinearity gives associativity, and alternation gives exponent $p$. Commutators are $(0,\omega(v,w))$, so the derived subgroup and center are both $0\times\F_p$. Take
\[
 G=H_{2n}\times H_{2n+2},\qquad K=H_{2n+1}\times H_{2n+1}.
\]
Both groups have order $p^{8n+6}$. In either quotient, $\rho(u)=\rank(\beta(u,-))$ counts the nonzero factors of $u$. The set $A$ of source vectors with $\rho\le1$ has size $p^{4n}+p^{4n+4}-1$. The corresponding target set $A'$ has size $2p^{4n+2}-1$. The difference is $p^{4n}(p^2-1)^2$.

Every edge preserves $\rho$ for any action $R$. Hence $N(A)\subseteq A'$. Equivalently, the lifts of $A$ have centralizers of order at least $m/p$, whereas the lifts outside $A'$ have centralizers of order $m/p^2$. This also proves nonisomorphism.

\paragraph*{The common CNF encoding.}
Use the variables of \Cref{sec:encoding}. In each row and column use a positive totality clause and all pairwise negative uniqueness clauses. Include the three positive identity units and the negative binary incidence conflicts from (G3). In cutting planes and $\ResCP$ we interpret a clause as the sum of its literal values being at least one, with Boolean bounds.

Ordinary cutting planes derives an upper bound of one for any row or column. Given the bound for a prefix of length $k\ge2$, add $k-1$ copies of it to the $k$ pairwise conflicts with the next variable. Divide by $k$ and round down. This proves the next bound since $\lfloor(2k-1)/k\rfloor=1$.

This derives (G1)--(G3) using only unit inequalities and polynomially many lines with $O(\log m)$-bit coefficients. Thus the orthogonal family inherits the width bound of \Cref{thm:rescp}. For the symplectic product family we give a direct cutting planes proof.

Let $Y,Z$ denote the row and column matches $x\mapsto h,y\mapsto t$, let $D$ be the cell match $(x,y)\mapsto(h,t)$ and let $E$ be the entry match $xy\mapsto ht$. By totality and the incidence conflicts,
\[
 1-D\le(m^2-1)(2-Y-Z),\qquad 1-E\le(m-1)(1-D).
\]
Indeed each other cell disagrees with at least one prescribed coordinate. With $M=(m^2-1)(m-1)$ we get $M(Y+Z)-E\le 2M-1$. Add $-(M-1)E\le0$ and divide by $M$ to obtain $Y+Z-E\le1$. Setting either input to the identity bounds the other indicator by its entry counterpart. Summing over all other images gives the reverse inequality. Thus the product inequality holds entirely in entry variables $X$.

Fix lifts $x$ of $A$ and $h$ outside the lifts of $A'$. Write $U=C_G(x)$ and $U'=C_K(h)$. For $y\in U,t\notin U'$, add the product inequalities for the two orders. The two outputs share a row and have distinct images, so rounding gives $X_{x,h}+X_{y,t}\le1$. Summing these exclusions with row lower bounds on $U$ and column upper bounds on $U'$ gives
\[
 |U|-|U'|\le |U|(m-|U'|)(1-X_{x,h}).
\]
As $|U|>|U'|$, division forces $X_{x,h}=0$. The lifted rows of $A$ outnumber the available columns over $A'$. Summation finishes a proof with polynomially many lines of polynomial bit-length.

\paragraph*{Partial maps.}
In the orthogonal family a position is a linear isometry from a subspace $D$ of $(U,P_+)$ onto a subspace of $(U,P_-)$. Apply it to each coordinate of $D^3$ and fix the center. This preserves the commutator map because every entry is a sum of pairings between coordinates. In the product family use one partial isometry per symplectic factor and again fix the center. In both cases this gives an isomorphism of subgroups, acting on cells coordinatewise. A position realizes a match if it maps the specified vertex to its specified image. Realized matches respect uniqueness, incidence and nonincidence, and the marked identities are always realized.

\paragraph*{Extending a position.}
A cell specifies two group elements. Covering any one vertex in either direction requires adjoining at most $h=6$ vectors in the orthogonal family and $h=2$ per factor in the product family. In one factor let $j<hn$ be the current dimension and $D_0$ the opposite ambient dimension. A new vector outside the domain prescribes $j$ independent linear conditions on its image by pairing with a basis, even for a degenerate domain, since the ambient form is nondegenerate. We count solutions outside the current image.

In a symplectic factor there are at least $p^{D_0-j}-p^j$ choices, with $D_0\ge4n$. In the orthogonal case we must also prescribe the norm. The orthogonal complement of the current image contains a hyperbolic plane. Indeed, in $k-1$ hyperbolic planes take the two complementary totally isotropic spaces. Each meets this complement in dimension at least $k-1-j$, and $2(k-1-j)>k-1$ since $j<6n$. By perfect duality the two intersections contain vectors pairing to one.

The affine solution space of dimension $D_0-j$ therefore splits into cosets of this plane. Each coset has a representative perpendicular to the plane, so prescribing the norm amounts to solving $2ab=t$ for some $t\in\F_p$. There are at least $p-1$ solutions. Removing the old image leaves at least $(p-1)p^{D_0-j-2}-p^j$ choices with $D_0=24n$. In both families the number of extensions is at least $B=p^{2n}$ and at least $p^{D_0-j-2}$. Each choice extends the isometry by linearity.

\paragraph*{Tree-like resolution.}
A path from the empty clause towards an input describes a sequence of pivot queries. At each resolution inference the answer selects the premise falsified by the extended assignment. Weakening needs no query. We maintain a partial isometry in each factor, initially on the zero subspace, together with a list of matches declined when both answers were possible. An extension is \emph{safe} if it realizes none of the listed matches.

A match already realized forces a positive answer. A match realized by no safe extension forces a negative answer. In every other case both branches remain. The positive branch takes a safe realizing extension restricted to the span of the old domain and the queried source coordinates in each factor. The negative branch adds the match to the list. All safe extensions respect the answers so far, since each step only narrows the set of admissible extensions.

The two budgets allow $n$ positive and $B$ negative answers at genuine choices. Until one budget is exhausted, each domain has dimension at most $h(n-1)$, leaving room for all $h$ extensions. Each listed match rules out at most one image at a single vector extension. Indeed the graphs of two extensions assigning different images to the same new vector intersect in the old graph. If both realized the match, every pair it prescribes in that factor would already belong to the old graph. All other coordinates remain unchanged, contradicting safety. This argument also applies to inverse maps.

With fewer than $B$ listed matches, a safe choice therefore remains at each step. Thus a safe extension can cover any vertex, so its totality clause cannot be falsified. Partial isomorphism protects all other inputs. Hence no leaf occurs with both budgets positive. With $a,b$ choices remaining, the two branches reduce $a$ or $b$ by one. Pascal's identity gives at least $\binom{a+b}{a}$ leaves by induction, starting at one when either budget vanishes. At the root $\binom{n+B}{n}\ge (B/n)^n=m^{\Omega(\log m)}$.

\paragraph*{Negative hyper-resolution.}
Here a positive input $\bigvee_i X_i$ and earlier negative lines $\neg X_i\vee D_i$ yield $\bigvee_i D_i$. We allow weakening of negative lines and arbitrary reuse. A position realizes a negative line if it realizes every match negated in the line, thus falsifying the clause. In each factor we consider the span of the source vectors of these matches, including both coordinates of a cell. Call the line large if at least one span has dimension at least $n$.

In each target factor fix an ordered list of $s=n-1$ independent vectors spanning a totally isotropic space. Such lists exist by the hyperbolic planes in both families. Choose source lists of the same kind and map them to the fixed lists in order. Consider the first negative line realized by any position extending these initial isometries. The empty clause ensures existence, minimality rules out weakening and isometry rules out input conflicts.

If the line is small, restrict the realizing maps to the spans of the lists and the line's vectors. Each dimension is at most $2n-2\le h(n-1)$. Extend to cover the vertex of the positive premise, inverting for a target vertex. This realizes some $X_i$ while retaining all matches of $D_i$, so the earlier line $\neg X_i\vee D_i$ was already realizable. Thus every choice of source lists requires a large line.

Choose the source lists independently in the different factors. In each factor condition $s$ independent uniform draws on forming an admissible list. After $j$ admissible draws the next vector must lie outside their span, be orthogonal to them and have zero self-pairing. The preceding extension count with all prescribed pairings zero gives conditional probability at least $p^{-j-2}$. Thus admissibility has probability at least $p^{-\binom{s}{2}-2s}$.

Fix a large line and a factor where its span has dimension at least $n$. Take $n$ independent source vectors $u_i$ among its matches with prescribed images $v_i$. For a source list $(a_j)$ and the fixed target list $(b_j)$, realization forces
\[
  \langle a_j,u_i\rangle=\langle b_j,v_i\rangle'
  \qquad (1\le i\le n,\ 1\le j\le s).
\]
The $n$ functionals on the left are independent by nondegeneracy. Before conditioning, the equations hold with probability $p^{-ns}$. Conditioning costs at most $p^{\binom{s}{2}+2s}$, and any other factor is independent. A union bound therefore requires at least
\[
 p^{ns-\binom{s}{2}-2s}=p^{(n-1)(n-2)/2}=m^{\Omega(\log m)}
\]
distinct negative lines for fixed $p$ as $n$ grows. Reusing a line covers no new lists. The extension step relies on a positive premise, which ordinary resolution need not have.

\paragraph*{A single-factor variant.}\label{par:rank-one}
For ranks $4n,4n+2$ and nullities $4n+2,4n$, we have $m=p^{8n+3}$ and $c=1$. The supplementary note \emph{Resolution lower bounds for marked group tables} proves the same tree bound and uses labels on the radicals to force $p^{n^2}/2$ distinct negative lines. See Appendix~\ref{sec:lean} for the Lean checks.
\end{document}